# Thickness-Dependent Oxidation of $1T\text{-}TaS_2$

*Iaroslav Lutsyk*[1*‡], *Maciej Rogala*[1], *Karol Szalowski*[1], *Pawel Krukowski*[1], *Michal Piskorski*[1], *Witold Kozlowski*[1], *Wojciech Rys*[1], *Dorota A. Kowalczyk*[1], *Johannes Binder*[2], *Andrzej Wysmolek*[2], *Yuji Kuwahara*[3], *Tomasz Sobol*[4], *Barbara Wolanin*[4], *Edyta Beyer*[4], *Magda Szczepanik*[4], *Anna Mandziak*[4], *Krzysztof Matlak*[4], *Sylwia Smarzewska*[5], *Martin Gmitra*[6,7], *Pawel J. Kowalczyk*[1], *and Pawel Dabrowski*[1*‡]

[1]University of Lodz, Faculty of Physics and Applied Informatics, Department of Solid-State Physics, Pomorska 149/153, 90-236 Lodz, Poland

[2]Faculty of Physics, University of Warsaw, Pasteura 5, 02-093 Warsaw, Poland

[3]Department of Precision Engineering, Graduate School of Engineering, Osaka University, 2-1 Yamada-oka, Suita 565-0871, Japan

[4]Solaris National Synchrotron Radiation Centre, Czerwone Maki 98, 30-392 Krakow, Poland

[5]University of Lodz, Faculty of Chemistry, Department of Inorganic and Analytical Chemistry, ul. Tamka 12, 91-403 Lodz, Poland

[6]Pavol Jozef Šafárik University in Košice, Institute of Physics, Park Angelinum 9, 04001 Košice, Slovakia

[7]Slovak Academy of Sciences, Institute of Experimental Physics, Watsonova 1935/47, 04001 Košice, Slovakia

# ABSTRACT

We investigate the long-term oxidation dynamics of 1T-$TaS_2$ flakes ranging from monolayer to bulk-like thicknesses on graphene/SiC. By combining multimodal microscopy and spectroscopy with density functional theory (DFT), we identify a pronounced thickness dependence in the oxidation behavior. Few-layer and bulk-like flakes undergo progressive degradation with the formation of $Ta_2O_5$ islands, accompanied by localized modification of nearby graphene regions. In contrast, monolayer 1T-$TaS_2$ exhibits a distinct oxidation response, characterized by long-term topographic stability, non-monotonic evolution of the surface potential, and the absence of comparable modification of adjacent graphene. We further demonstrate that scanning tunneling microscopy (STM) enables localized reduction of oxide coverage, providing a route for STM-based nanoscale surface modification, controlled thinning, and preparation of monolayer 1T-$TaS_2$/graphene regions for probing substrate-induced effects. Supported by DFT modeling, we propose a thickness-dependent oxidation model in which dimensionality and substrate-induced modifications contribute to the distinct response of monolayer and multilayer 1T-$TaS_2$. These findings clarify key aspects of the ambient stability of transition metal dichalcogenides (TMDCs) with charge density waves (CDWs) and suggest routes for controlled oxidation and local surface modification in $TaS_2$-based heterostructures.

$1T\text{-}TaS_2$ is one of the most intriguing layered TMDCs, known for its complex phase diagram governed by periodic lattice distortions (PLD) coupled with CDWs.[1–3] These strong electron-electron and electron-lattice correlations give rise to remarkable emergent phenomena, such as Mott transitions,[2] superconductivity,[2,4] chiral,[5,6] and quantum spin liquid states.[7,8] Interestingly, the CDW phases of $1T\text{-}TaS_2$ can be manipulated by external stimuli, including electric fields,[9–13] optical[14–18] or electrical pulses,[19,20] and applied pressure.[4,21,22] In addition, structural modifications, including Se doping[21,23] and a reduction in the number of layers[9,24] provide further control over the CDW phase behavior. This tunability makes $1T\text{-}TaS_2$ highly promising for next-generation non-volatile memories (phase-change memory),[25] neuromorphic computing elements,[26,27] ultrafast switches,[14,28,29] oscillators,[30] optoelectronic devices[31–33] and as a platform for studying correlated quantum phenomena in two-dimensional systems.[8,34] In addition, $1T\text{-}TaS_2$ has been shown to be highly resistant to proton[35] and X-ray radiation,[36] indicating its potential for use in radiation-tolerant electronic systems for space applications and other extreme environments.

A major obstacle to the technological exploitation of $1T\text{-}TaS_2$ is its rapid degradation under ambient conditions.[9,10,37–39] Oxidation of the topmost layers leads to structural and electronic deterioration, suppressing CDW order and altering device performance.[9,10] As a result, protective encapsulation (e.g., using graphene, hBN) is typically required to preserve its intrinsic properties, complicating fabrication and integration.[9,10,37]

Oxidation of $1T\text{-}TaS_2$ can also be advantageous: the naturally formed surface oxide, $Ta_2O_5$, is a high-k dielectric[38] and has been demonstrated as a gate-insulating layer in field-effect transistors (FETs).[38] Furthermore, $TaO_x/TaS_2$ heterostructures can be used simultaneously as an active component in MOSFET transistors and memristors.[40–42] These findings indicate that controlled oxidation of 1T-$TaS_2$ may be exploited as a fabrication strategy rather than merely being a limitation.

Despite its importance, the oxidation process of 1T-$TaS_2$ remains poorly understood. Only a few studies have reported observations of oxidation,[9,10,37,38,43] and, to the best of our knowledge, no systematic long-term investigations of the thickness-dependent oxidation behavior of 1T-$TaS_2$ have been reported to date. Critical questions, such as the thickness dependence of oxidation kinetics, the behavior of monolayer (1L) 1T-$TaS_2$, the role of the supporting substrate (e.g., graphene) in influencing stability, and the possibility of self-limited oxidation of 1T-$TaS_2$ thin flakes remain unanswered, thereby hindering both the practical use of 1T-$TaS_2$ and the rational design of devices.

In this study, we present a long-term analysis of the oxidation behavior of 1T-$TaS_2$ flakes deposited on bilayer graphene (BLG)/SiC, monitoring their evolution under ambient conditions from the first hours of exposure to several years. By combining atomic force microscopy (AFM) and Kelvin probe force microscopy (KPFM) with synchrotron-based X-ray photoelectron spectroscopy (XPS) and scanning transmission X-ray microscopy (STXM), we investigate the oxidation dynamics of flakes with varying thicknesses, from monolayer to bulk-like samples, and identify how the oxidation behavior depends on the number of layers. We observe a distinct oxidation response in 1L 1T-$TaS_2$ compared to its few-layer (FL) counterparts. Moreover, using STM, we demonstrate that surface oxides can be locally removed at the nanoscale, providing a route for controlled thinning of 1T-$TaS_2$ flakes. This approach enables the preparation of 1L 1T-$TaS_2$/graphene/SiC regions and allows investigation of substrate-induced structural and electronic effects by STM. STM observations, supported by DFT calculations for the 1L 1T-$TaS_2$/graphene system, provide insight into substrate-induced modifications of the monolayer that may contribute to its distinct oxidation response. Finally, integrating our experimental results with theoretical modeling, we propose a thickness-dependent multi-step oxidation model for $1T\text{-}TaS_2$ across different thickness regimes. Our results clarify key aspects of the oxidation behavior of $1T\text{-}TaS_2$ and suggest routes for controlled surface engineering of TMDC-based heterostructures.

# RESULTS AND DISCUSSION

## 1. Thickness-Dependent Oxidation of $1T\text{-}TaS_2$.

To investigate the long-term aging mechanisms and oxidation dynamics in both thin and bulk $1T\text{-}TaS_2$, we fabricated a $1T\text{-}TaS_2$/graphene/SiC heterostructure. This was achieved by mechanically exfoliating $1T\text{-}TaS_2$ flakes and transferring them onto CVD-grown BLG on SiC substrates in an inert argon atmosphere inside a glovebox. The samples were subsequently exposed to ambient air (Figure 1a schematically presents the fabrication process), and their surface evolution was monitored using AFM and KPFM.

The aging behavior and structural transformations of $1T\text{-}TaS_2$ flakes with different thicknesses were systematically monitored over 345 days of air exposure. This long-term study revealed clear thickness-dependent degradation effects, observed at several locations across different $1T\text{-}TaS_2$ flakes. The results from the first location are summarized in Figure 1, while additional data and experimental details for all studied locations are provided in the Supporting Information (SI).

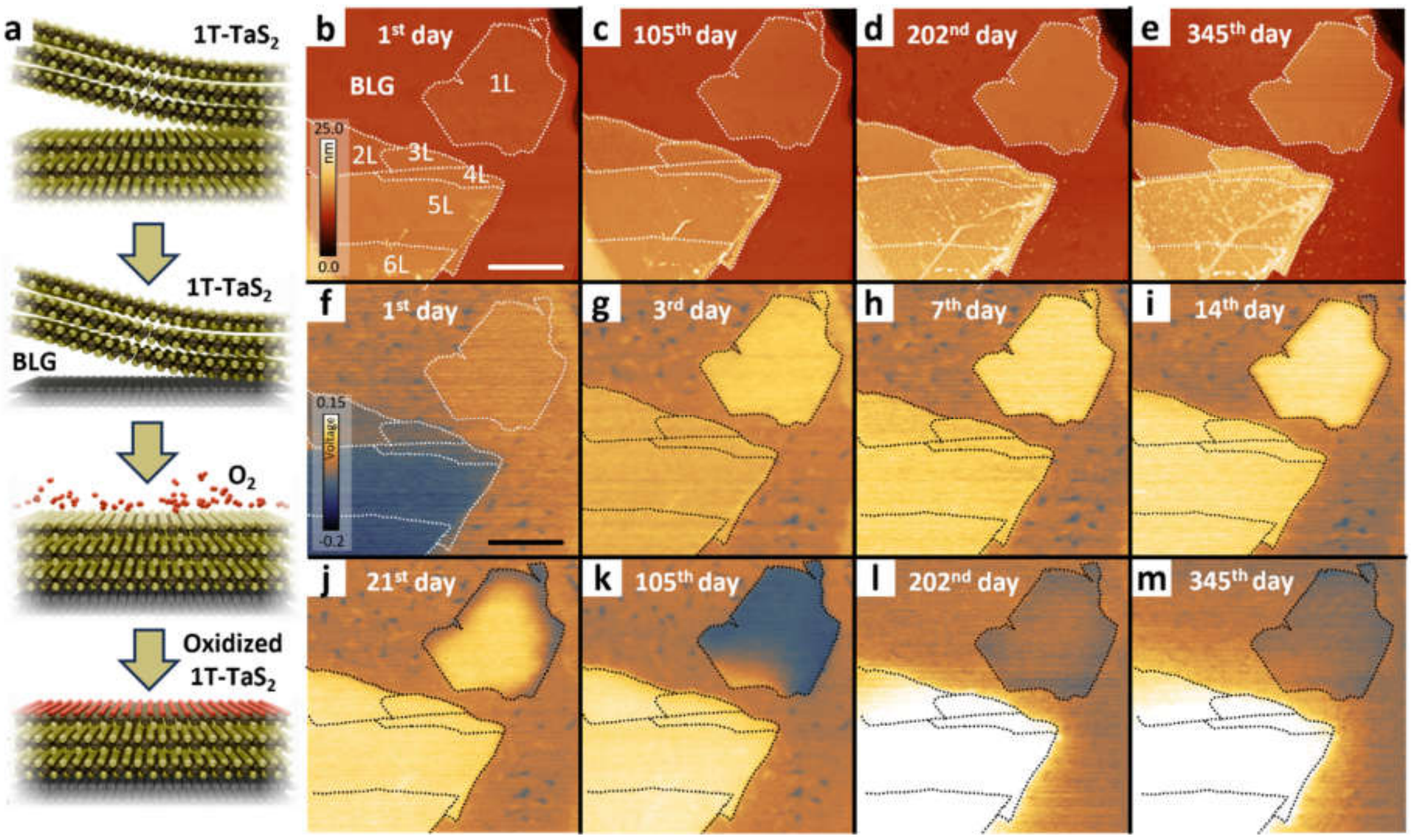

**Figure 1.** (a) Schematic illustration of the fabrication steps for the 1T-$TaS_2$ sample. (b-e) AFM and (f-m) KPFM measurements of 1T-$TaS_2$ flakes with different thicknesses on the BLG/SiC substrate recorded at RT after varied durations of air-exposure. Scale bars – 2 µm.

## AFM measurements of few-layer 1T-$TaS_2$ regions (3–6L)

An analysis of the AFM topographies of 1T-$TaS_2$ flakes with thicknesses ranging from 3L to 6L (see Figure 1b) shows that, from the first day (7 hours after exposure to air) up to 50 days of air exposure, no significant morphological signs of surface degradation are observed (see Figures 1b and S1a-i for the first location, and Figure S2a-i for the second location). The first visible indications of surface degradation in the FL flakes were observed on day 105 of air exposure (see Figures 1c, S1j, and S2j). These changes were primarily observed in flakes with a thickness of 5–6L, where isolated islands began to form. Additionally, visible degradation of wrinkles, flake edges, and surrounding regions was evident – an expected phenomenon, as these areas are known to be most susceptible to the influence of oxygen and moisture, a fact previously confirmed for TMDC materials.[44,45]

Over time, the surface of the 5–6L 1T-$TaS_2$ flakes gradually and non-uniformly became covered with island-like protrusions, indicating a progressive degradation of the FL structure that is clearly visible in Figure 1d,e (also in Figures S1k,l and S2k,l). Significant degradation was also observed in 3L and 4L flakes after 202 days of exposure. For these thinner flakes (Figure 1d,e), the formation of island-like protrusions is notably non-uniform. In the case of the 3L flake (see Figure 1d), the area near the flake edge is completely covered with island-like protrusions, while in the central region (at the interface with 2L and 4L areas), the island density noticeably decreases. A similar pattern is observed in the 4L flake (see Figure 1d,e).

At this stage, several important features of the aging process in 1T-$TaS_2$ flakes become evident: (I) Aging of 1T-$TaS_2$ is a complex, long-term process that lasts for months or even years and gradually changes the surface morphology of the flakes; (II) These long-term changes are thickness-dependent – specifically, the size of the island-like protrusions varies with the flake thickness. The island-like protrusions are the largest in 5–6L flakes, smaller in 4L flakes, and the smallest in 3L flakes (see Figure 1d,e).

This trend is further supported by the root-mean-square (RMS) roughness data shown in Figure S3a,b. Even more compelling evidence of this correlation comes from AFM measurements performed on a separate flake after prolonged exposure (2 years and 10 months) under ambient conditions (see Figure S4), further supporting the observed dependence of the size and density of island-like protrusions on the number of layers in 1T-$TaS_2$.

## AFM measurements of 2L 1T-$TaS_2$

The surface morphology evolution of the 2L 1T-$TaS_2$ flake exhibits distinct behavior compared to that of FL. Signs of degradation in the 2L 1T-$TaS_2$ flake were observed significantly earlier than in the thicker flakes (see Figures S1 and S2). The appearance of island-like protrusions was detected as early as the third day of air exposure (see appearance of small dots in Figures S1b and S2c).

Over time, the 2L flake became uniformly covered with small island-like protrusions, significantly finer in size than those observed on FL flakes and close to the resolution limit of the AFM (see Figures 1d,e and S2k,l). At later stages of observation (see Figures S4), isolated small island-like protrusions can be seen on an otherwise smooth surface, which is quite unusual compared to the typical degradation or aging processes (deformation and defects in the form of cracks and holes) observed in other low-dimensional TMDCs.[44]

## AFM measurements of 1L 1T-$TaS_2$

Among the investigated flake thicknesses, monolayer 1T-$TaS_2$ exhibits the most distinct behavior. Analysis of the AFM topographies (Figures 1, S1, and S2) reveals no significant changes in surface morphology over the entire measurement period. The RMS roughness of the 1L region shows only minor variations, consisting of an initial decrease followed by a slight increase at later exposure times (Figure S3a,b). These changes likely reflect subtle early-stage surface rearrangements followed by rapid morphological stabilization.

The long-term topographic stability of the monolayer is evident from the comparison between the first-day images (Figures 1b and S2b) and those acquired after 345 days (Figures 1e and S2l). No island-like protrusions, edge-localized holes, or disruptions of surface continuity comparable to those observed in FL regions were detected. This behavior is highly unusual compared to that of thicker flakes and is particularly striking considering that morphological degradation, including cracks and edge-localized holes, has also been reported for chemically more stable monolayer materials, such as $MoS_2$ and $WS_2$, under ambient conditions.[44,46]

The absence of the degradation signatures typically observed in FL 1T-$TaS_2$ flakes does not imply that the monolayer remains unchanged. Instead, it indicates that air exposure modifies 1L 1T-$TaS_2$ without producing the pronounced island-like topographic features observed in thicker flakes. AFM measurements reveal a time-dependent variation in the apparent monolayer thickness (Figure S7a), suggesting that subtle surface or interfacial changes occur despite the absence of clearly visible morphological degradation. The strongest evidence that the evolution of 1L differs from that of FL 1T-$TaS_2$ is provided by the KPFM results discussed below.

## KPFM measurements of 1L, 2L, and FL 1T-$TaS_2$

A previous KPFM study of bulk 1T-$TaS_2$ showed that the pristine surface exhibits a significantly lower surface potential (SP) than the oxidized or degraded surface and interpreted this contrast in terms of changes in the local work function (WF).[37] In the sign convention used here, the measured SP is given by $V_s=(\Phi_t-\Phi_s)/e$, where $\Phi_t$ and $\Phi_s$ are the work function of the AFM tip and sample surface, respectively, and $e$ is the elementary charge. Consequently, provided that the tip work function remains stable, an increase in SP corresponds to a decrease in the sample WF. This relationship supports the use of KPFM as a sensitive probe of oxidation-induced electronic changes in 1T-$TaS_2$. Following this approach, we monitored the time-dependent SP evolution of 1L, 2L, and FL regions over an extended period of ambient exposure (further details of the measurement procedure are provided in the SI).

Within this framework, the KPFM measurements reveal a clear thickness dependence of the SP already at the earliest stages of air exposure (Figures 1f, S5a, and S6b). The 1L region exhibits the highest SP, whereas the FL regions show the lowest values, with the 2L region displaying an intermediate response. In particular, the pronounced SP shift observed for the monolayer is consistent with a more rapid early-stage modification than in the thicker regions.

In addition to the difference in degradation rates between 1L and FL flakes, KPFM measurements reveal a nonlinear evolution of the SP in 1L 1T-$TaS_2$. In the FL regions, the SP increases during the first days of air exposure and then remains within a comparatively narrow range up to ~100 days (Figures 1f-m, S5, S6, and S7b). SP values referenced to BLG/SiC at and after approximately 202 days are interpreted qualitatively because of changes in the reference substrate at late exposure times (Figure S7b). In contrast, the SP of the 1L region initially follows a similar trend, increasing in the same direction as the FL regions during the early stages of air exposure (Figures 1f-h and S6b-h). This behavior persists up to approximately 14 days of exposure (Figures 1i and S7b), at which point the SP values of the FL and 1L regions become comparable (Figure S7b,c). Beyond this point, however, a noticeable decrease in SP is observed at the edges of the 1L flake relative to its central region, indicating that the subsequent air-induced modification of 1L differs from that of the FL regions.

The SP reduction within the 1L continued progressively throughout the entire observation period, ultimately leading to a uniform SP distribution across its surface (see Figure 1l,m). However, this process was not spatially uniform. As shown in Figure 1j,k, the SP reduction initiated at the flake edges and gradually propagated toward the center. Interestingly, at the boundary of the 1L adjacent to the neighboring FL region, the SP decreased more slowly than in other parts of the flake. This spatial trend suggests that the proximity of thicker regions influences the SP evolution in the adjacent 1L. The effect of FL regions on the SP dynamics of the 1L is even more evident in the additional KPFM data collected at a second location (see Figure S6).

## AFM and KPFM measurements of BLG/SiC

Analysis of the AFM and KPFM data shows that time-dependent changes occurred not only in the 1T-$TaS_2$ flakes but also in the underlying graphene substrate, particularly in regions directly adjacent to the flakes (see Figure 1d,e and Figure S3h-j). After prolonged exposure to air, the first signs of change of the graphene surface surrounding the 1T-$TaS_2$ flakes appeared around 202 days in the form of pits of various sizes and small islands (see Figure S3e). These changes continued to develop and became more pronounced by 485 days of exposure (see Figure S3g-j). These features are clearly visible in the AFM images (Figure S3h-j) and are indirectly confirmed by the time-dependent increase in graphene roughness RMS measured at two different locations (see Figure S3a,b).

Furthermore, KPFM maps (see Figure 1l,m) show elevated SP values in the graphene regions adjacent to the FL 1T-$TaS_2$ flakes, along with a gradient in SP as a function of distance from the flakes. This spatial variation further confirms alterations in the graphene caused by proximity to the degrading 1T-$TaS_2$. Note, due to the observed degradation of graphene, it cannot be used as a SP reference for samples older than 202 days (see Figure 1l,m).

Since the most pronounced changes in graphene occur in the immediate vicinity of the 1T-$TaS_2$ flakes and gradually diminish with increasing distance, we attribute these morphological alterations to oxidation- and degradation-related processes originating in 1T-$TaS_2$. The modification of graphene may result from chemical reactions involving oxygen and moisture in ambient air, together with sulfur oxide species potentially released during the oxidation of 1T-$TaS_2$. Moreover, such localized graphene modification was observed only near FL 1T-$TaS_2$ flakes and not in proximity to 1L flakes, providing further evidence that the oxidation mechanism in 1L 1T-$TaS_2$ fundamentally differs from that in its FL counterparts. A detailed discussion of the possible graphene modification mechanisms and the associated chemical pathways is provided in Section 2 of the SI, although the chemical pathway remains to be established.

## 2. Chemical Pathways of Oxidation.

To directly identify the chemical composition of the degraded 1T-$TaS_2$ surface, synchrotron-based XPS measurements were performed on pristine bulk 1T-$TaS_2$ exfoliated under ultra-high vacuum (UHV) conditions, as well as on samples exposed to ambient atmosphere for one day, three days, and one year (Figure 2a).

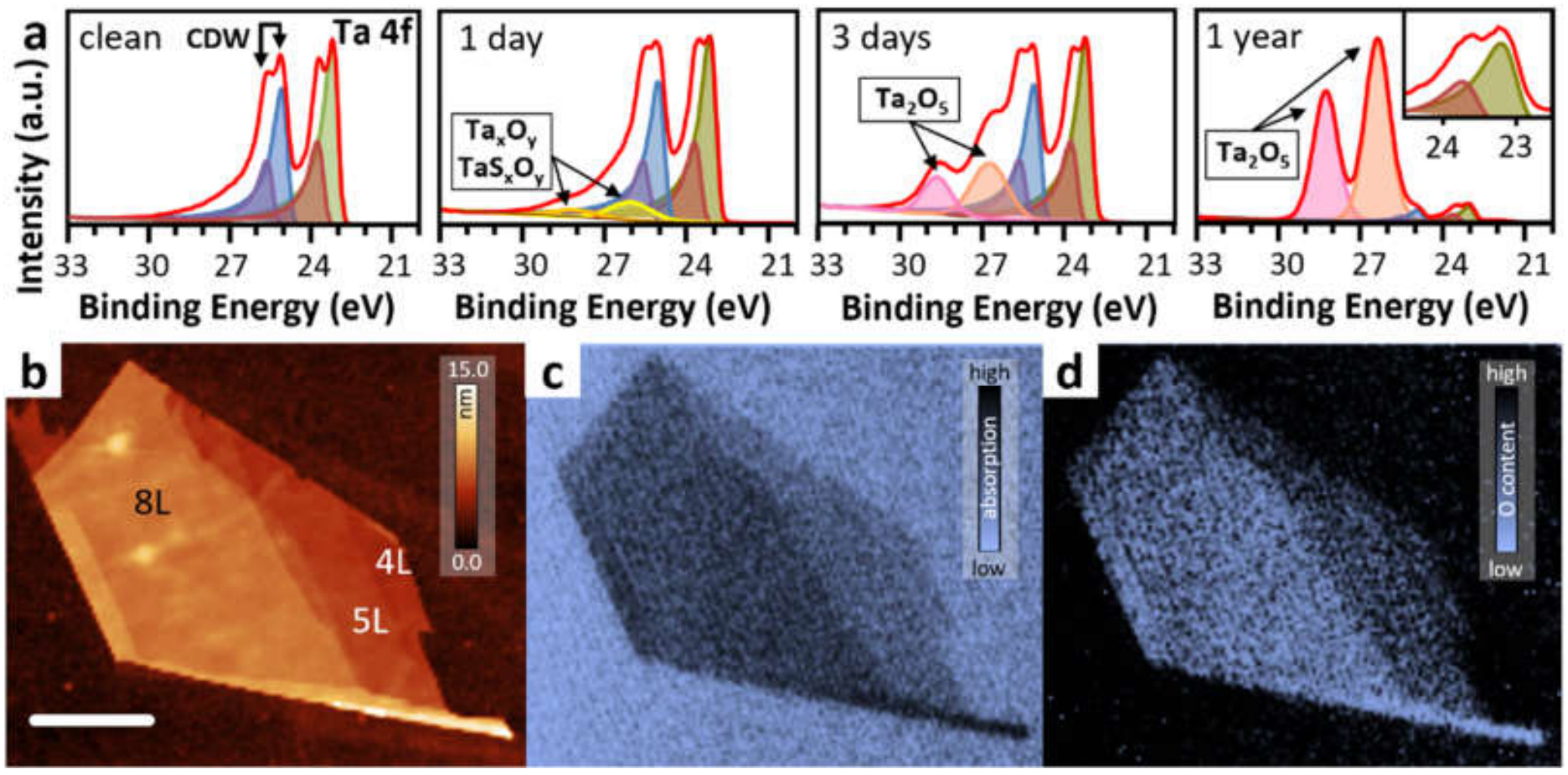

**Figure 2.** (a) Synchrotron-based XPS measurements at RT for pristine bulk 1T-$TaS_2$ and after 1 day, 3 days, and 1 year of air exposure. (b) AFM image and (c,d) STXM results showing the correlation between flake thickness and the normalized O K-edge signal. (d) Oxygen-sensitive contrast obtained from the O K-edge signal at 538 eV and normalized to the pre-edge absorption at 520 eV. Scale bar – 1 µm.

For pristine 1T-$TaS_2$ in the nearly commensurate charge density wave (NC-CDW) phase,[3] each peak in the Ta 4f core-level doublet exhibits two distinct components (at 23.2, 25.2 eV and 23.6, 25.6 eV). This splitting originates from the formation of Star-of-David clusters composed of 13

Ta atoms,[47] where in-plane charge transfer from outer Ta atoms toward the central atom leads to a nonuniform local electron density and, consequently, to additional splitting of the $Ta^{4+}$ $4f_{5/2}$ and $4f_{7/2}$ peaks.[48,49]

After just one day of exposure to ambient conditions, XPS spectra reveal two additional low-intensity peaks around 26.1 and 28.2 eV (see Figure 2a), ascribed to Ta-O formation and indicating partial oxidation of the $1T\text{-}TaS_2$ surface and the formation of the tantalum oxides with different Ta oxidation states (e.g., $TaS_xO_y$, $Ta_xO_y$). Prolonged air exposure of $1T\text{-}TaS_2$ (3 days) leads to a reduction in the intensity of the $Ta^{4+}$ $4f_{5/2}$ and $4f_{7/2}$ peaks (characteristic for $1T\text{-}TaS_2$) together with an intensity increase and energy shift of Ta-O maxima, which are located at binding energy of 26.7 and 28.6 eV, corresponding to the $Ta^{5+}$ $4f_{7/2}$ and $4f_{5/2}$ doublet of stoichiometric $Ta_2O_5$, respectively. This indicates the formation of a stoichiometric oxide phase after a few days of oxidation.[38] Although $Ta_2O_5$ becomes the dominant oxide at this stage, the noticeable broadening of the Ta-O peaks (i.e., increase in the full width at half maximum) suggests the continued presence of tantalum suboxides with lower Ta oxidation states. This behavior indicates that during short-term exposure (approximately within the first 7 days, based on combined XPS and KPFM data), oxidation proceeds through a sequence of intermediate suboxide states before reaching the fully oxidized $Ta_2O_5$ phase.

After prolonged exposure to air (over one year), the peaks associated with $Ta^{5+}$ dominate over the $Ta^{4+}$ 4f peaks, indicating the formation of a $Ta_2O_5$ overlayer on the $1T\text{-}TaS_2$ surface and suggesting a gradual slowing of the oxidation process. Notably, even after such long-term exposure (see inset in Figure 2a), the characteristic $Ta^{4+}$ peak splitting associated with the CDW phase remains visible. This observation indicates that (i) CDW-related electronic order remains detectable in the underlying, incompletely oxidized $1T\text{-}TaS_2$, (ii) the oxidation kinetics slow down significantly with time, and (iii) the effective oxide thickness after one year is estimated to be approximately 1.5–2.5 nm based on the XPS attenuation analysis (for details on the oxide thickness estimation procedure, see the Materials and Methods section).

Overall, the XPS results are fully consistent with the AFM and KPFM measurements and together demonstrate that oxidation of bulk-like 1T-$TaS_2$ is a gradual, long-term process. Initial surface oxidation proceeds rapidly through suboxide formation, while the prolonged exposure leads to the development of amorphous $Ta_2O_5$ islands that passivate the underlying material.

To extend our previous analysis of the thickness dependence of the degradation mechanism to data on the chemical composition of 1T-$TaS_2$ thin flakes, we performed STXM analysis. STXM captures images by raster-scanning a focused X-ray beam over the sample and detecting transmitted intensity, allowing for the acquisition of local X-ray absorption spectra from selected regions.

In Figure 2b, an AFM image of a 1T-$TaS_2$ flake deposited on a $Si_3N_4$ membrane after 3 days of air exposure shows regions with thicknesses of 8L, 5L, and 4L. The corresponding STXM absorbance image acquired below the oxygen K-edge (at 520 eV) is presented in Figure 2c. A clear correlation between AFM and STXM data presented in Figure 2b,c is observed: thicker regions (e.g., 8L) show higher X-ray absorption compared to thinner regions (4–5L), which is expected due to greater material volume. However, due to the limited spatial resolution of STXM, we cannot reliably distinguish absorption differences between the 4L and 5L regions, or between thinner flakes in general.

In addition to thickness contrast, STXM enables oxygen-sensitive mapping by probing at the O K-edge (538 eV). The STXM oxygen map (Figure 2d) reveals an increase in the oxygen-related signal with flake thickness, with the 8L region exhibiting stronger contrast than the 5L and 4L regions. This observation indicates a thickness-dependent distribution of oxygen-containing material and can be interpreted in the context of the AFM and KPFM results discussed above.

It should be noted that, due to the limited thickness of the flake shown in Figure 2c-d, more advanced spectroscopic investigations (particularly X-ray absorption scans at photon energies corresponding to the Ta edge) were not feasible because of insufficient signal intensity. To verify the reliability of the oxygen-edge analysis for such ultrathin flakes, additional STXM measurements were performed on significantly thicker 1T-$TaS_2$ flakes. The results of these complementary experiments are presented in the SI (Figure S8), where thickness-dependent oxidation behavior is also clearly observed.

Overall, the STXM oxygen maps (see Figure 2d) reveal a clear increase in oxygen signal with increasing flake thickness already after three days of air exposure. This observation reflects a larger amount of oxidized material in thicker flakes, which is expected, given their higher tantalum content and greater volume available for oxidation. Importantly, the higher oxygen signal in thicker regions does not imply a faster oxidation rate. Instead, it indicates that thicker flakes are capable of forming a larger quantity of oxide, whereas thinner flakes, despite oxidizing more rapidly, produce a smaller total amount of oxide due to their limited material volume. In this context, STXM provides complementary chemical information that is fully consistent with the AFM and KPFM results, while offering direct spatial insight into the thickness-dependent distribution of oxygen within 1T-$TaS_2$ flakes.

## 3. **Nanoscale Oxide Removal and STM Nanolithography.**

To gain deeper insight into the surface morphology and oxidation behavior of degraded 1T-$TaS_2$ flakes, ultra-high-vacuum (UHV) STM measurements were performed on 1T-$TaS_2$ flakes deposited on a BLG/SiC substrate after 64 days of exposure to ambient air. Surprisingly, after several scans, a STM-modified $1T\text{-}TaS_2$ surface exhibiting a well-defined CDW pattern was observed (see Figure 3a). This observation is somewhat unexpected, as the surface of the flake is expected to be covered by an oxide layer after prolonged air exposure.

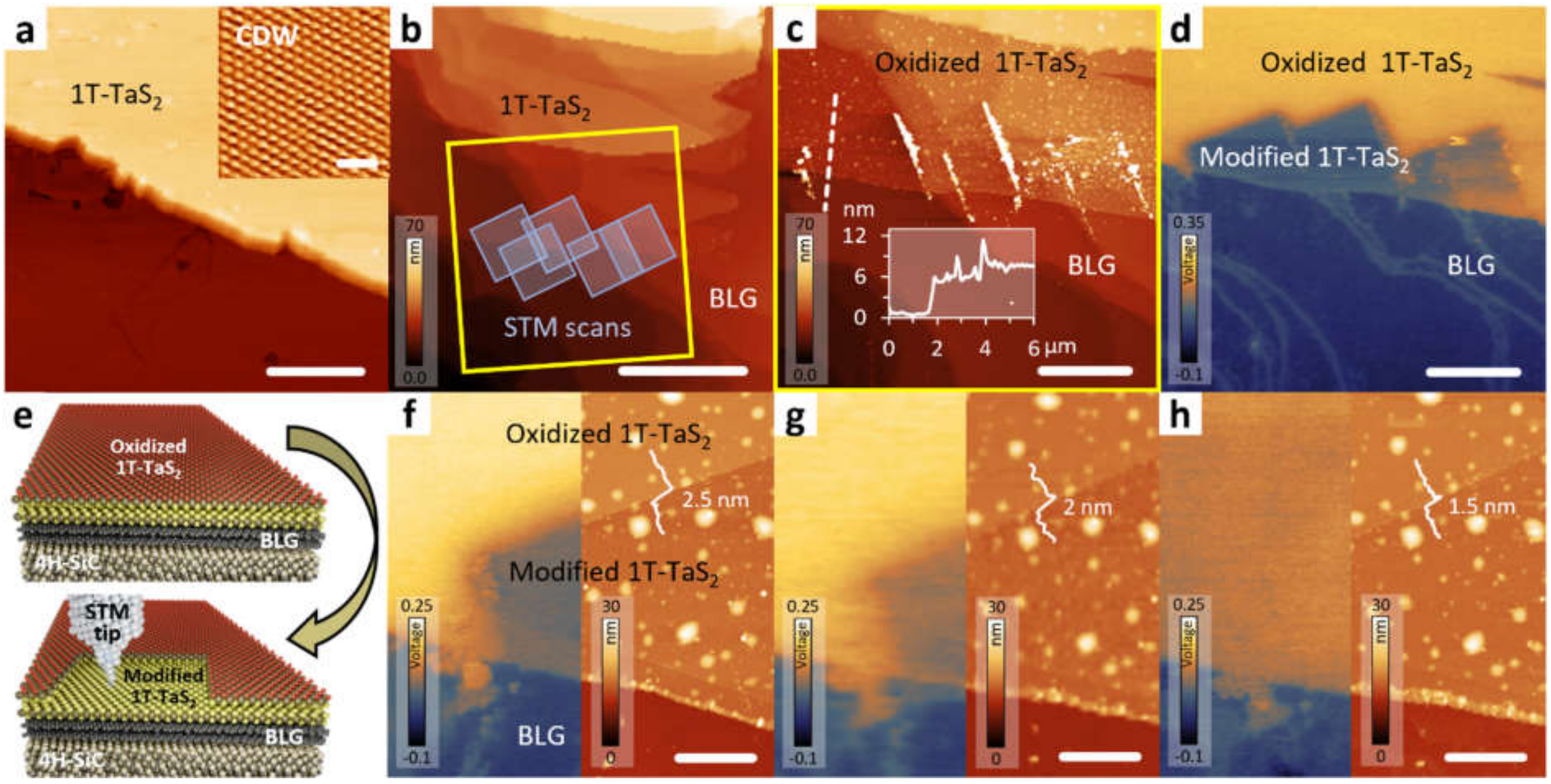

**Figure 3.** (a) RT-STM image ($V_b = 0.3$ V, $I_s = 300$ pA) acquired on the oxidized $1T\text{-}TaS_2$/BLG/SiC heterostructure (64 days of air exposure) under UHV conditions. The scale bar – 10 nm. Inset scale bar – 4 nm. (b) Scheme of the scanning sequence by STM and AFM/KPFM. The scale bar – 10 µm. (c) AFM topography and (d) KPFM map for $1T\text{-}TaS_2$ flakes with oxidized and modified regions after STM scanning. Scale bars – 5 µm. (e) Schematic model illustrating modification of the oxidized $1T\text{-}TaS_2$ surface by the STM tip through removal of the oxide layer. AFM topographies and KPFM maps recorded after (f) 3 days, (g) 9 days, and (h) 31 days of atmospheric exposure. White scale bars – 5 µm.

To better understand the changes that occurred during the STM measurements, the scanned area was subsequently examined using AFM and KPFM in air. Figure 3b shows the AFM topography of the 1T-$TaS_2$ flake prior to the STM measurement, with schematic indications of the STM scan area under the UHV (blue squares in Figure 3b) and the AFM scan area acquired after the STM measurements (yellow square in Figure 3b,c). As shown in the AFM image acquired after the STM scanning (Figure 3c), a noticeable accumulation of material is observed at the edges of the STM scan region. This suggests that the material was moved from the central scanning area toward its edges during STM imaging. The process of material redistribution during STM scanning is illustrated in Figure S9.

Simultaneously with the AFM measurements, KPFM was employed to map the SP of the same region (Figure 3d). A pronounced SP contrast is observed between the STM-scanned area and the surrounding surface. The oxidized regions exhibit significantly higher SP values, characteristic of oxidized 1T-$TaS_2$. In contrast, the STM-scanned region exhibits a lower SP, as expected for pristine 1T-$TaS_2$.[37] The observed SP contrasts are consistent with the results presented in Figure 1.

The AFM and KPFM data shown in Figure 3 indicate that, under typical scanning conditions, the STM tip initially interacts with the amorphous oxide layer covering the 1T-$TaS_2$ surface. During repeated STM scanning, this oxide layer is progressively removed, ultimately exposing the underlying 1T-$TaS_2$ surface (see Figure 3e). Once the oxide is removed, a well-defined CDW pattern becomes clearly observable in STM images (see inset in Figure 3a). This observation is consistent with the XPS results, which indicate that CDW-related electronic order remains detectable beneath the surface oxide. The STM results further demonstrate that CDW order is preserved within the flake even after 64 days of air exposure. A similar oxide removal process on 1T-$TaS_2$ surfaces has previously been reported using contact-mode AFM.[37] These findings demonstrate that the amorphous oxide layer on 1T-$TaS_2$ can be removed with relatively high spatial precision using an STM tip.

## Reoxidation of STM-cleaned regions

Further analysis of the oxidation dynamics within the STM-modified region was performed using AFM and KPFM. The results obtained after 3, 9, and 31 days of the air exposure are shown in Figure 3f-h, respectively. In each panel, the left half displays the SP map acquired by KPFM, while the other half shows the corresponding AFM topography. Together, they cover the same scanned area (see Figure S10 in the SI for the complete datasets).

The step heights discussed below were determined from individual AFM cross-sectional profiles taken at selected locations (see Figure 2f-h), whereas the values reported in Table S1 represent spatially averaged apparent heights of the STM-modified and unmodified regions relative to the graphene substrate. The cross-sectional profile in Figure 3f (after 3 days of air exposure) reveals that the pit created by the STM tip is approximately 2.5 nm deep (see also Figure S10a). The simultaneously recorded SP map shows a pronounced contrast between the STM-modified region and the surrounding unmodified (oxidized) areas of 1T-$TaS_2$. Specifically, the SP in the cleaned region is significantly lower (~0.06 V) than in the unmodified region (~0.2 V). This indicates that the freshly exposed 1T-$TaS_2$ surface inside the pit does not oxidize instantaneously to the same extent as the surrounding area, but undergoes gradual reoxidation, consistent with the oxidation behavior observed for FL 1T-$TaS_2$ in Figure 1.

The AFM images also reveal randomly distributed islands of varying size (Figures 3f-h and S10a-c). These features are not related to oxidation or degradation of 1T-$TaS_2$. Instead, they likely originate from the mechanical exfoliation and transfer process, during which trapped gas pockets or interfacial wrinkles can form between graphene and 1T-$TaS_2$ flakes (argon in our case). Importantly, the corresponding SP maps (Figures 3f-h and S10d-f) do not exhibit the characteristic contrast associated with amorphous $Ta_2O_5$ islands (cf. Figure S4), confirming that these features are unrelated to oxidation.

After 9 days of air exposure (Figure 3g), the depth of the STM-modified region decreases to approximately 2.0 nm (see cross sections in Figures 3g and S10b), indicating ongoing oxidation of the previously STM-modified surface. Consistently, KPFM reveals an increase in SP in the modified region compared to the 3-day measurement (Figures 3g and S10e), reflecting the progressive formation of surface oxides.

After 31 days of exposure (Figure 3h), the local step height between the modified and unmodified regions further decreases to approximately 1.5 nm, while the difference between their spatially averaged apparent heights is approximately 1 nm (Table S1). Based on the AFM height profiles and the SP data summarized in Table S1, we estimate that the material removed during STM scanning corresponds approximately to one or two original 1T-$TaS_2$ layers in a flake that had been exposed to air for about two months. Notably, the SP values in the modified and unmodified regions become nearly identical after 31 days (Figures 3h and S10f), indicating that the most active stage of tantalum oxide formation in FL flakes (5–8L) occurs during the early period of air exposure, after which oxidation slows markedly but does not fully cease, in agreement with the long-term oxidation trends observed in Figures 1 and S5.

These results not only highlight the limitations of STM and contact-mode AFM for noninvasive characterization of oxidized 1T-$TaS_2$ surfaces, since both techniques can mechanically remove the surface oxide, but also provide insight into the timescale of reoxidation after local oxide removal. In particular, our combined STM/AFM/KPFM analysis indicates that oxidation of the STM-cleaned multilayer 1T-$TaS_2$ region proceeds over a period of weeks under ambient conditions. This temporal sensitivity opens a pathway for controlled surface modification and enables STM-based nanolithography with nanoscale spatial selectivity through repeated cycles of controlled oxidation and oxide removal.

## 4. Substrate-Induced Effects in Ultrathin 1T-$TaS_2$.

The pronounced thickness dependence of oxidation revealed above raises a key physical question: is the anomalous oxidation behavior observed in the 1L 1T-$TaS_2$ an intrinsic property of the monolayer itself, or is it primarily driven by interactions with the supporting graphene substrate? Addressing this question requires controlled access to ultrathin regions within the same flake and the ability to directly probe their structural and electronic properties at the nanoscale. Here, we exploit STM-based nanolithography as a unique tool to locally remove surface oxides and progressively thin 1T-$TaS_2$ flakes down to the monolayer limit, enabling direct investigation of thickness-dependent CDW modulation and substrate interactions within a single heterostructure.

Using the STM nanolithography approach described above, we locally removed surface oxides from 1T-$TaS_2$ flakes and created well-defined regions with thicknesses ranging from 1L to 5L, in which the CDW periodicity is clearly resolved (see STM data in Figure 4a). Although the 1L and 2L regions in the flake shown in Figure 4a are relatively small, and CDW imaging in these areas is partially distorted due to strong interactions between tip and step-edge, the STM data nevertheless allow quantitative determination of step-edge heights in the 1T-$TaS_2$ structure. The corresponding height distribution is summarized in the histogram in Figure 4b. The apparent step heights range from ~0.3 nm for 1L, ~0.4 nm for 2L, and approach the expected ~0.5 nm for thicker regions. We attribute these deviations from the bulk interlayer spacing, at least in part, to the interaction between 1T-$TaS_2$ and the underlying graphene substrate, which may modify the local density of states (LDOS) probed by STM and, consequently, affect the apparent step height in tunneling measurements.

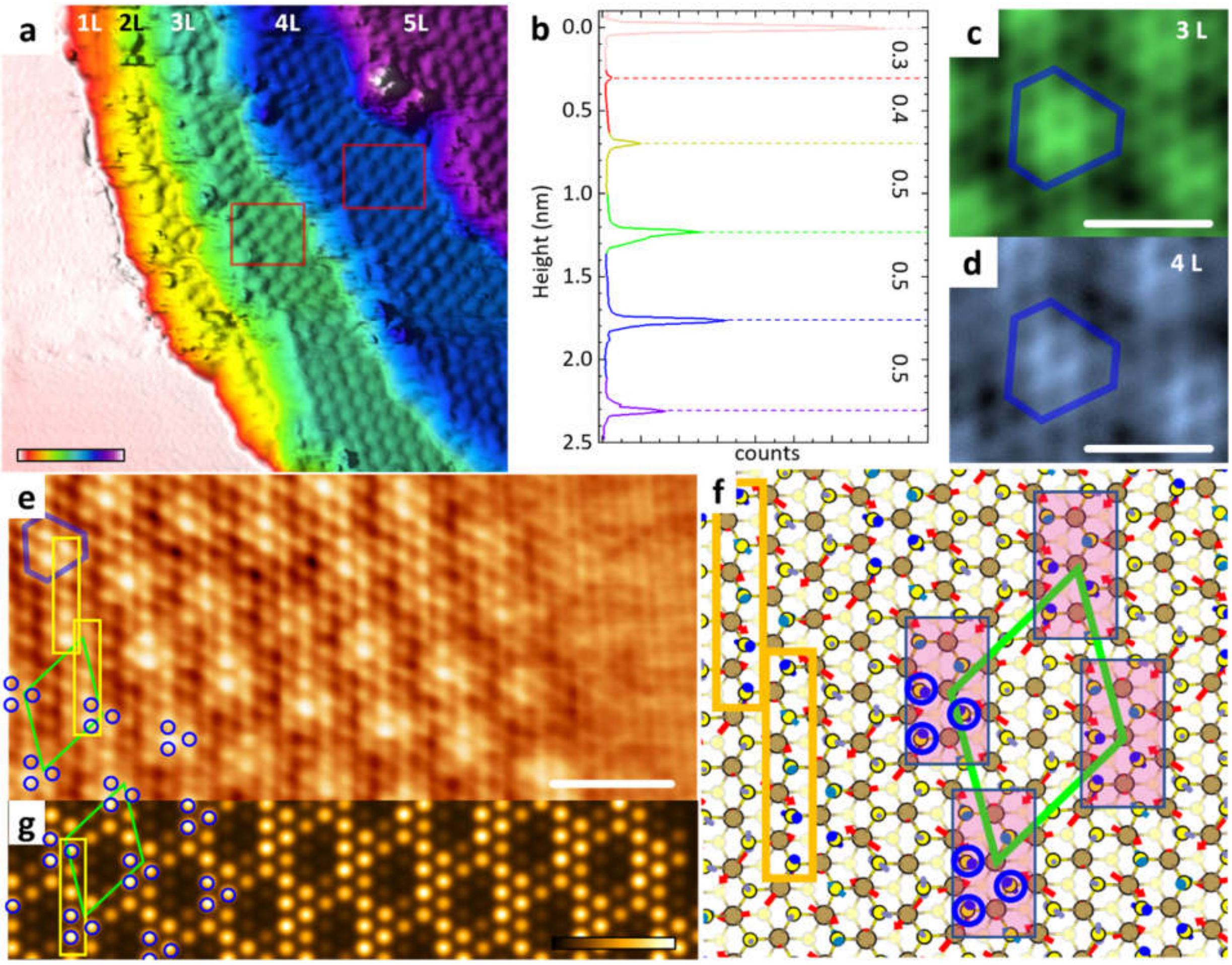

**Figure 4.** (a) STM image showing a 1T-$TaS_2$ flake deposited on graphene with 1–5L thick terraces. The width of the scale bar – 5 nm. Color scale covers heights up to 2.5 nm. (b) The height histogram of the data is shown in (a). Estimated heights are given in nm. FFT-enhanced atomic-resolution STM images recorded on (c) 3L and (d) 4L 1T-$TaS_2$ have been shown. Scale bars – 1 nm. (e) STM image ($V_b$ = 0.9 V, $I_s$ = 100 pA) showing 1L 1T-$TaS_2$ on the graphene substrate. The scale bar – 2 nm. (f) Model of “bridge” configuration with DFT-calculated displacement of Ta and S atoms indicated using arrows. The length of the arrows for sulfur is scaled by a factor of 2 relative to tantalum displacements. Rectangles indicate Ta atoms shifting toward the central one. (g) Height

map constructed from DFT-calculated sulfur atom displacements. Dark and bright colors correspond to lower and higher vertical positions of sulfur atoms, respectively. Scale – 2 nm.

High-resolution STM images further enable analysis of CDW modulation in 3L and 4L 1T-$TaS_2$. The obtained images (Figure 4c-d) clearly reveal the characteristic CDW pattern and sulfur atom modulations (blue equiangular hexagon in Figure 4c,d), in good agreement with the DFT model (Figure S12a,b) and STM data for bulk 1T-$TaS_2$ (Figure S12c). This indicates that the CDW modulation in 3L and 4L flakes remains essentially unchanged compared to the bulk.

In contrast, the influence of graphene on CDW modulation and LDOS redistribution becomes evident in STM measurements of a region containing a relatively large 1L 1T-$TaS_2$ area on BLG. The atomic-resolution STM topography of this region is shown in Figure 4e. While the overall CDW structure closely resembles the theoretical model (Figure S12a,b) and STM data for thicker flakes (Figures 4c,d), distinct vertical rows of atoms appear between adjacent CDW clusters. These rows, each consisting of five atomically resolved features (highlighted by yellow rectangles in Figure 4e), indicate a modified STM contrast relative to bulk 1T-$TaS_2$, consistent with changes in the local electronic structure and/or lattice distortion. This modification is most likely induced by the interaction between the 1L 1T-$TaS_2$ and the underlying graphene.

To further elucidate the role of substrate interaction, we performed DFT simulations of a 1L 1T-$TaS_2$/graphene heterostructure. Three stacking configurations (hollow, top, and bridge) were considered (Figures S12d-f), defined by the relative position of the central Ta atom in the Star-of-David cluster with respect to the graphene lattice. Among these, the bridge configuration is energetically most favorable, with the top and hollow configurations being higher in energy by 9.2 meV and 25.6 meV per supercell, respectively. Consequently, the subsequent analysis focuses on the bridge configuration.

The relaxed 1L 1T-$TaS_2$/graphene heterostructure (Figure 4f) exhibits pronounced proximity-induced distortions in the PLD of 1T-$TaS_2$. Instead of the conventional Star-of-David pattern (Figure S12a), the Ta sublattice displays an elongated distortion, in which eight Ta atoms are displaced along the perimeter of a rectangular motif, while three central Ta atoms remain nearly undistorted. Two additional Ta atoms remain at the center of the supercell (marked by a green diamond in Figure 4e,f). This distortion breaks the centrosymmetry of the Ta sublattice and introduces a stripe-like modulation. Subtle but systematic distortions are also observed in the sulfur sublattice, including a raised triangular arrangement of three sulfur atoms, which is directly resolved in the STM topography (blue circles in Figure 4e,f).

The sulfur atom displacements are visualized in Figure 4g, where the displacement magnitude is encoded as intensity, analogous to Figure S12b. Rows of displaced sulfur atoms are clearly visible, with the most elevated atoms marked by blue circles. The vertical sulfur rows observed experimentally in Figure 4e are reproduced in the simulations and highlighted by the yellow rectangle in Figure 4g. The close correspondence between the experimental STM contrast (Figure 4e) and the DFT-calculated sulfur displacement pattern (Figure 4g) supports the interpretation of substrate-induced modifications of the CDW-related lattice distortion in 1L 1T-$TaS_2$.

These results demonstrate that the interaction between 1L 1T-$TaS_2$ and graphene is sufficiently strong to modify both the CDW and PLD, consistent with earlier reports on strong proximity coupling in graphene-covered bulk 1T-$TaS_2$ flakes.[37,50] In the context of this work, this proximity effect provides a plausible microscopic contribution to the anomalous oxidation behavior of the monolayer If the graphene substrate significantly alters the electronic structure and lattice distortion of 1L 1T-$TaS_2$, it is reasonable to expect that it also affects the adsorption and reaction pathways of oxygen and water molecules, thereby leading to oxidation dynamics that differ qualitatively from those observed in thicker flakes.

## 5. Thickness-Dependent Oxidation Model of 1T-$TaS_2$

Based on the comprehensive experimental and theoretical results presented above, we propose a thickness-dependent model describing the oxidation-driven aging of 1T-$TaS_2$ flakes under ambient conditions. Both our data and previous studies consistently indicate that oxidation is the primary mechanism governing the environmental degradation of 1T-$TaS_2$.[9,10,38,43] The presence of moisture may further accelerate this process and enhance structural degradation, as reported for other TMDC materials.[46] Figure 5a-c summarizes the proposed oxidation pathways for FL, 2L, and 1L 1T-$TaS_2$.

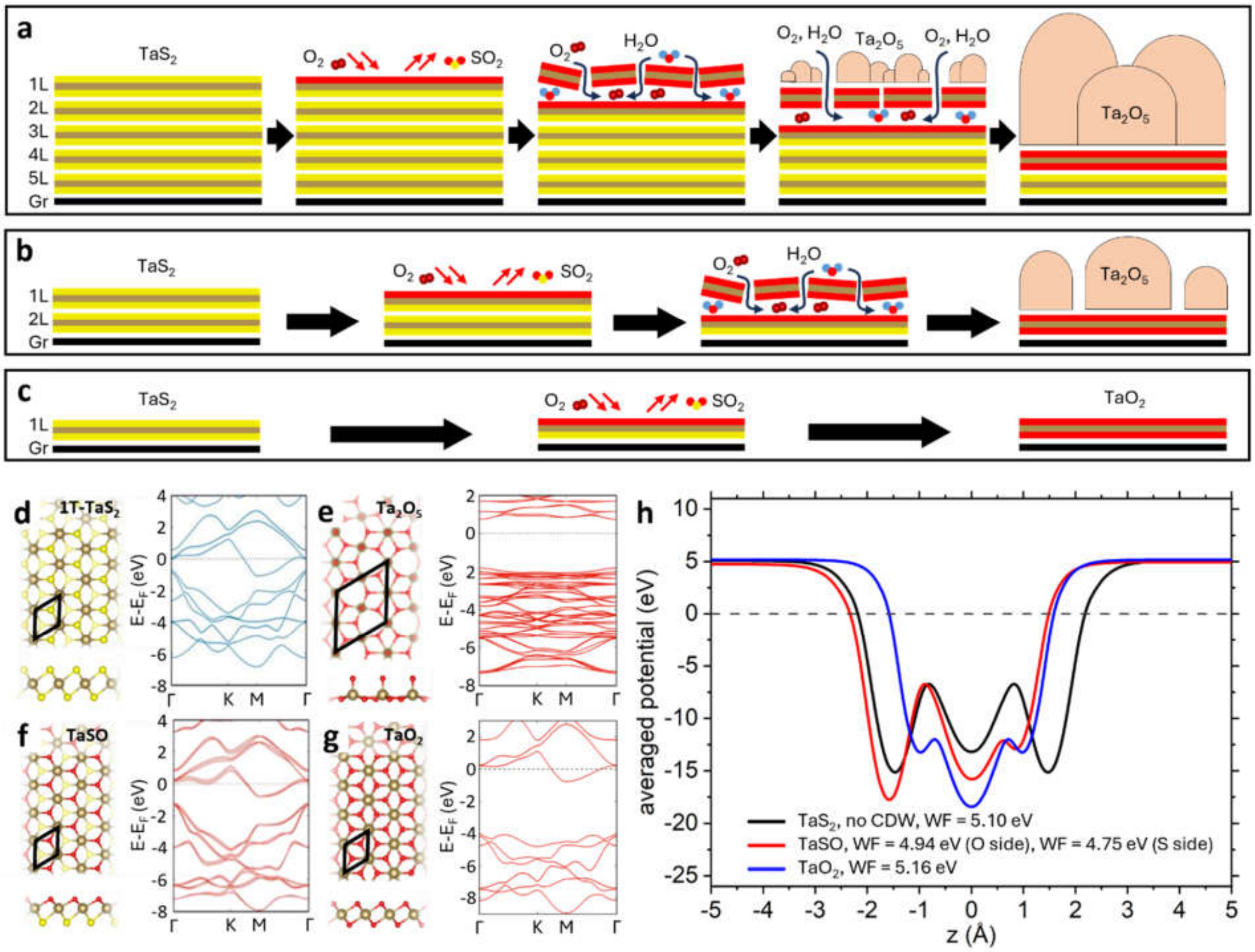

**Figure 5.** Proposed model of the stepwise oxidation process in (a) FL, (b) 2L, and (c) 1L 1T-$TaS_2$. (d-h) DFT calculations of the electronic structure and work function for 1L 1T-$TaS_2$ and possible forms of tantalum oxides.

## FL 1T-$TaS_2$

We begin with FL 1T-$TaS_2$, for which the oxidation pathway can be described most comprehensively. The initial stage involves rapid oxidation of the topmost layer, flake edges, and defect sites. Substitution of sulfur by oxygen at these locations is accompanied by the release of sulfur oxide species, as supported by theoretical calculations.[39] During the early stage, tantalum suboxides (e.g., $TaS_xO_y$, $Ta_xO_y$) form transiently before the system evolves toward stoichiometric $Ta_2O_5$. The onset of surface degradation becomes detectable within minutes of exposure to air, as indicated by the attenuation of the CDW-related diffraction features in the LEED pattern (Figure S15).

Progressive oxidation destabilizes the topmost 1T-$TaS_2$ layer and weakens interlayer coupling, creating pathways for deeper penetration of oxygen and water through defects and edges. This marks the transition to the next stage, during which the surface of the FL 1T-$TaS_2$ becomes populated with small amorphous $Ta_2O_5$ islands that emerge from suboxide $Ta_xO_y$ species formed as a result of the breakdown of the surface 1T-$TaS_2$ layer. The final stage involves full or partial oxidation of several upper layers, where the penetration depth and oxidation degree depend on multiple factors such as air exposure time, humidity, temperature, pressure, and the density of structural defects or strain within the flake, leading to the formation of stable amorphous $Ta_2O_5$ islands. These islands cover and may partially passivate the underlying unoxidized 1T-$TaS_2$, thereby slowing further oxidation of the material. This multistep oxidation scenario involving suboxide intermediates is consistently supported by our AFM, KPFM, STM, and XPS results.

### 2L 1T-$TaS_2$

In the case of 2L 1T-$TaS_2$, oxidation proceeds through qualitatively similar stages as in FL samples. Initial surface oxidation leads to the formation of suboxide species, followed by the appearance of amorphous $Ta_2O_5$ islands at later stages. However, due to the limited amount of available tantalum in the bilayer, oxide formation remains spatially inhomogeneous, resulting in discrete oxide islands rather than a continuous overlayer. This behavior is evident in late-stage AFM and KPFM data (Figure S4), where oxide-covered regions exhibit elevated SP compared to the surrounding areas. Importantly, the size and surface coverage of these islands remain smaller than in FL flakes, reflecting the limited oxide-forming capacity of thinner crystals (Figures S3d-g and S4c-f).

## 1L 1T-$TaS_2$

The oxidation behavior of 1L 1T-$TaS_2$ is fundamentally different from that of thicker flakes. AFM topographies do not reveal any noticeable morphological changes even after prolonged air exposure, except for minor variations in RMS roughness at the earliest stages (see Figures 1, S1, S2, and S3a-b). In contrast, KPFM measurements show pronounced and spatially inhomogeneous changes in SP: an initially nearly uniform increase in SP across the entire monolayer is followed by a gradual decrease that starts at the flake edges and progressively propagates toward the center. The coexistence of morphological stability and pronounced SP evolution suggests that degradation in the monolayer may proceed predominantly through chemical or interfacial modifications rather than through the development of pronounced topographic defects.

To account for this behavior, we propose a two-step oxidation model. At the early stage, partial substitution of sulfur by oxygen in the upper sulfur sublayer may produce oxygen-substituted TaSO-like configurations. At later stages, further substitution of sulfur atoms on the bottom side of the monolayer may promote the evolution toward more oxidized configurations, such as $TaO_2$-like states. A key factor that may stabilize such intermediate oxide configurations is the pronounced vdW interaction between the 1L 1T-$TaS_2$ and the graphene substrate, as demonstrated in the previous section, which can modify the local electronic structure and reaction energetics.

## DFT Support

To further test the proposed oxidation pathway of the 1L 1T-$TaS_2$, we performed DFT calculations for pristine 1L 1T-$TaS_2$ and several model oxide configurations, including TaSO, $TaO_2$, and $Ta_2O_5$ structures (Figure 5d-h; additional details are provided in Figures S13-S14). The calculated electronic structures show that, among the considered phases, $Ta_2O_5$ exhibits the largest band gap (Figure 5e), consistent with its dielectric character.[51,52] At low tunneling bias, the insulating nature of the oxide suppresses the tunneling current, causing the STM feedback loop to bring the tip closer to the underlying conductive 1T-$TaS_2$, thereby facilitating mechanical interaction with and removal of the surface oxide during STM scanning.

Importantly, DFT yields a clear trend in the calculated WF for pristine 1L 1T-$TaS_2$ and the model suboxide configurations (Figures 5h and S16): the energetically most favorable hollow TaSO configuration has a lower WF than the reference 1T-$TaS_2$ structure, whereas the $TaO_2$ configuration has a WF comparable to that of 1T-$TaS_2$. Because the SP obtained by KPFM is determined by the WF difference between the tip and the sample, these trends provide a natural framework to interpret the non-monotonic SP evolution observed experimentally for the 1L 1T-$TaS_2$. Specifically, the initial SP increase during the first ~14 days is consistent with the formation of a lower-WF TaSO-like suboxide configuration, while the subsequent SP decrease toward values close to pristine 1T-$TaS_2$ is consistent with an evolution toward a $TaO_2$-like configuration with a WF similar to 1T-$TaS_2$. It should be noted that the WF calculations for $TaS_2$, TaSO, and $TaO_2$ were performed for isolated monolayers without explicit inclusion of the graphene substrate or CDW modulation. Therefore, the calculated WF trends are used for a qualitative interpretation of the experimental SP evolution. Despite these limitations, the agreement between the calculated WF trends and the experimentally observed SP evolution supports the plausibility of the proposed two-step oxidation scenario for the monolayer.

# CONCLUSIONS

In summary, by combining AFM, KPFM, XPS, STXM, and STM measurements with DFT calculations, we systematically investigated the thickness-dependent oxidation mechanisms of 1T-$TaS_2$ flakes ranging from monolayer to bulk-like thicknesses on BLG/SiC. We show that oxidation of FL 1T-$TaS_2$ proceeds through a multistep pathway leading to the formation of $Ta_2O_5$ islands, whose size and density increase with the number of layers. This process is also accompanied by modification of the graphene surrounding the oxidized FL flakes. In contrast, the monolayer exhibits fundamentally different oxidation behavior, characterized by long-term topographic stability, a non-monotonic evolution of the SP, and the absence of detectable modification of the adjacent graphene. By correlating KPFM measurements with DFT-calculated WFs, we propose that the monolayer follows an oxidation pathway distinct from the conventional formation of $Ta_2O_5$ islands. In the proposed model, oxidation in 1L 1T-$TaS_2$ proceeds via sulfur-to-oxygen substitution, initially forming TaSO-like configurations and subsequently evolving toward $TaO_2$-like states. The anomalous oxidation behavior of the monolayer may be related to its strong vdW interaction with graphene, which modifies the CDW/PLD and may contribute to the stabilization of intermediate oxidation states.

Furthermore, we demonstrate that STM enables highly localized removal of the surface oxide, providing a nanolithography route to expose the underlying 1T-$TaS_2$ and prepare well-defined 1L 1T-$TaS_2$/BLG/SiC regions. Atomic-resolution STM imaging, supported by DFT calculations, reveals a pronounced proximity effect of graphene on the CDW-related structural modulation in the monolayer, providing a possible microscopic explanation for its anomalous oxidation behavior.

These findings advance the understanding of interfacial interactions between TMDCs and substrates as well as oxidation mechanisms in two-dimensional materials, and they provide a basis for controlled surface engineering and the integration of CDW-based materials into future nanoelectronic and quantum devices.

## MATERIALS AND METHODS

### Sample Preparation

The substrate was prepared from a commercially available SiC wafer. Graphene was grown by chemical vapor deposition (CVD) using propane as the carbon precursor. Hydrogen intercalation during the growth process was carried out to obtain BLG.

Before transferring $1T\text{-}TaS_2$, the graphene/SiC substrate was heated to 300° C for approximately 1 hour under a pressure of $1 \times 10^{-9}$ mbar. The substrate was then transferred to the glovebox using a vacuum suitcase maintained at $1 \times 10^{-6}$ mbar. After connecting the suitcase to the glovebox, the connector was pumped down to $1 \times 10^{-3}$ mbar and flushed with high-purity argon (99.9999%). Finally, the valve between the suitcase and the glovebox was opened, allowing the sample transfer.

For STXM measurements, $1T\text{-}TaS_2$ flakes were exfoliated and transferred onto commercially available silicon nitride ($Si_3N_4$) membrane substrates to ensure X-ray transparency and compatibility with transmission-based imaging.

Bulk $1T\text{-}TaS_2$ crystals were purchased from HQ Graphene and exfoliated inside the glovebox under an argon atmosphere using the blue tape method. Several types of adhesive films with different adhesion strengths were used, including PDMS-based gels (Gel-Pak®).

### AFM/KPFM Measurements

An NT-MDT Ntegra Aura system was used for AFM and KPFM studies of the sample under ambient conditions. The semi-contact mode was employed for topography measurements, while the two-pass amplitude modulation KPFM mode was used to measure the SP. Gwyddion 2.56 was used to analyze and prepare AFM and KPFM data.[53]

## STM Measurements

The STM measurements were performed under ultrahigh vacuum (UHV) conditions using a VT-STM/AFM microscope (Omicron GmbH, currently Scienta Omicron) and an LT-STM USM1400 microscope (Unisoku Co.). The STM measurements were performed with either a mechanically cut tip made of 90% Pt–10% Ir alloy wires (Goodfellow) or with an etched Pt/Ir tip (Unisoku Co.). The STM measurements presented in Figure 3a were performed at room temperature (293 K) with $V_b$ = 0.3 V and $I_s$ = 300 pA. The atomic-resolution STM image presented in Figure 4e was acquired at 78 K with $V_b$ = 0.9 V and $I_s$ = 100 pA. The analysis of the STM data was performed using WSxM 5.0 Develop 7.0 Image Browser[54] and MAS software developed by the authors.

## Synchrotron Measurements

The XPS and STXM measurements were performed on the Polish National Synchrotron Radiation Centre SOLARIS[55] at the PHELIX and DEMETER beamlines, respectively.

High-resolution XPS spectra were acquired on the PHELIX beamline using a SPECS PHOIBOS 225 hemispherical analyzer. The measurements were performed at the magic angle of 54.7° between the incident photon beam and the analyzer lens axis. The spectra were recorded at room temperature (≈ 297 K) using a photon energy of 200 eV with a pass energy of 20 eV. XPS data processing and peak fitting were performed using CasaXPS software.[56] The core-level spectra were fitted using an asymmetric Lorentzian line shape LA(4) to account for the intrinsic asymmetry of metallic and semi-metallic core-level lines, with a U2 Tougaard background subtraction. To estimate the thickness of the $Ta_2O_5$ layer from the XPS data, a standard exponential photoelectron attenuation model was used. In this model, the inelastic mean free paths were taken as $\lambda(Ta_2O_5) = 0.57$ nm and $\lambda(1T\text{-}TaS_2) = 0.62$ nm. These values were obtained from the NIST Database for the Simulation of Electron Spectra for Surface Analysis (SESSA), version 2.2.2. The resulting oxide thickness should be regarded as an effective thickness because the attenuation model assumes a simplified overlayer geometry, whereas AFM measurements reveal a spatially nonuniform oxide morphology.

STXM is a high-resolution instrument for imaging and spectromicroscopy using soft X-rays. In STXM, a monochromatic synchrotron beam is focused onto the sample by a Fresnel zone plate, while an order-sorting aperture selects the desired diffraction order and suppresses unfocused radiation. The sample, positioned at the focal plane, is raster-scanned with a piezoelectric stage, and the transmitted X-ray intensity is recorded using a photomultiplier tube operating in photon-counting mode, which enables detection of very weak signals. Because soft X-rays are strongly absorbed in air, the optical system operates in vacuum or, when necessary, in a helium atmosphere.

STXM provides lateral spatial resolution of about 20–100 nm and enables the acquisition of image stacks as a function of photon energy, yielding spatially resolved absorption spectra and detailed chemical information. The instrument is optimized for chemical and spectroscopic analysis of materials over length scales ranging from tens of nanometers to several millimeters.[57]

## DFT Calculations

All the DFT non-collinear calculations, including spin-orbit interaction, were performed using QUANTUM ESPRESSO plane wave code[58,59] using fully relativistic pseudopotentials[60] with projector augmented-wave (PAW) approach[61] and applying Perdew-Burke-Ernzerhof (PBE) formulation[62] of generalized gradient approximation (GGA). vdW interactions were accounted for according to Refs.[63,64]; a dipole correction following Ref.[65] was applied. Further details are given in the SI.

# ASSOCIATED CONTENT

**Supporting Information.** Additional AFM and KPFM measurements, including extended time-dependent analysis of thickness-dependent oxidation; supplementary STXM characterization of bulk flakes; STM-induced oxide removal and post-modification oxidation dynamics; LEED measurements; and detailed DFT calculations of 1L 1T-$TaS_2$, 1L 1T-$TaS_2$/graphene heterostructures, and tantalum oxide phases. Additional discussion of graphene degradation mechanisms is also provided. (PDF)

# AUTHOR INFORMATION

## Corresponding Author

*Iaroslav Lutsyk (iaroslav.lutsyk@uni.lodz.pl);

*Pawel Dabrowski (pawel.dabrowski@uni.lodz.pl).

University of Lodz, Faculty of Physics and Applied Informatics, Department of Solid-State Physics, Pomorska 149/153, 90-236 Lodz, Poland.

## Author Contributions

The manuscript was written through contributions of all authors. All authors have given approval to the final version of the manuscript. The authors declare no competing financial interest.

‡These authors contributed equally.

# ACKNOWLEDGMENT

This work was financially supported by the National Science Centre (Poland) under grant 2025/59/D/ST11/02390, 2024/55/B/ST11/01717, and 2018/30/E/ST5/00667. Research at the

National Synchrotron Radiation Centre SOLARIS is supported by the Ministry of Science and Higher Education, Poland, under contract no. 1/SOL/2021/2. This research was supported by a project co-financed by the Polish Minister of Science under contract no. 2025/WK/01. We gratefully acknowledge Polish high-performance computing infrastructure PLGrid (HPC Center: ACK Cyfronet AGH) for providing computer facilities and support within computational grant no. PLG/2025/018673. We thank Iwona Pasternak and Wlodek Strupinski for providing high-quality graphene/SiC substrates that made this study possible.

## ABBREVIATIONS

TMDCs, transition metal dichalcogenides; BLG, bilayer graphene; PLD, periodic lattice distortions; CDW, charge density wave; AFM, atomic force microscopy; KPFM, kelvin probe force microscopy; XPS, X-ray photoelectron spectroscopy; STXM, Scanning Transmission X-ray Microscopy; STM, scanning tunneling microscopy; DFT, density functional theory; 1L, monolayer; FL, few layers; SP, surface potential; WF, work function.

# REFERENCES

(1) Rossnagel, K. On the Origin of Charge-Density Waves in Select Layered Transition-Metal Dichalcogenides. *J. Phys. Condens. Matter* **2011**, *23* (21), 213001.

(2) Wang, Y. D.; Yao, W. L.; Xin, Z. M.; Han, T. T.; Wang, Z. G.; Chen, L.; Cai, C.; Li, Y.; Zhang, Y. Band Insulator to Mott Insulator Transition in $1T\text{-}TaS_2$. *Nat. Commun.* **2020**, *11* (1), 4215.

(3) Lutsyk, I.; Rogala, M.; Dabrowski, P.; Krukowski, P.; Kowalczyk, P. J.; Busiakiewicz, A.; Kowalczyk, D. A.; Lacinska, E.; Binder, J.; Olszowska, N.; Kopciuszynski, M.; Szalowski, K.; Gmitra, M.; Stepniewski, R.; Jalochowski, M.; Kolodziej, J. J.; Wysmolek, A.; Klusek, Z. Electronic structure of commensurate, nearly commensurate, and incommensurate phases of $1T\text{-}TaS_2$ by angle-resolved photoelectron spectroscopy, scanning tunneling spectroscopy, and density functional theory. *Phys. Rev. B* **2018**, *98* (19), 195425.

(4) Dong, Q.; Li, Q.; Li, S.; Shi, X.; Niu, S.; Liu, S.; Liu, R.; Liu, B.; Luo, X.; Si, J.; Lu, W.; Hao, N.; Sun, Y.; Liu, B. Structural Phase Transition and Superconductivity Hierarchy in $1T\text{-}TaS_2$ under Pressure up to 100 GPa. *npj Quantum Mater.* **2021**, *6* (1), 20.

(5) Zhao, Y.; Nie, Z.; Hong, H.; Qiu, X.; Han, S.; Yu, Y.; Liu, M.; Qiu, X.; Liu, K.; Meng, S.; Tong, L.; Zhang, J. Spectroscopic Visualization and Phase Manipulation of Chiral Charge Density Waves in $1T\text{-}TaS_2$. *Nat. Commun.* **2023**, *14* (1), 2223.

(6) Yang, H. F.; He, K. Y.; Koo, J.; Shen, S. W.; Zhang, S. H.; Liu, G.; Liu, Y. Z.; Chen, C.; Liang, A. J.; Huang, K.; Wang, M. X.; Gao, J. J.; Luo, X.; Yang, L. X.; Liu, J. P.; Sun, Y. P.; Yan, S. C.; Yan, B. H.; Chen, Y. L.; Xi, X.; Liu, Z. K. Visualization of Chiral Electronic Structure and Anomalous Optical Response in a Material with Chiral Charge Density Waves. *Phys. Rev. Lett.* **2022**, *129* (15), 156401.

(7) Law, K. T.; Lee, P. A. 1T-$TaS_2$ as a Quantum Spin Liquid. *Proc. Natl. Acad. Sci.* **2017**, *114* (27), 6996–7000.

(8) Mañas-Valero, S.; Huddart, B. M.; Lancaster, T.; Coronado, E.; Pratt, F. L. Quantum Phases and Spin Liquid Properties of 1T-$TaS_2$. *npj Quantum Mater.* **2021**, *6* (1), 69.

(9) Yu, Y.; Yang, F.; Lu, X. F.; Yan, Y. J.; Cho, Y.-H.; Ma, L.; Niu, X.; Kim, S.; Son, Y.-W.; Feng, D.; Li, S.; Cheong, S.-W.; Chen, X. H.; Zhang, Y. Gate-Tunable Phase Transitions in Thin Flakes of 1T-$TaS_2$. *Nat. Nanotechnol.* **2015**, *10* (3), 270–276.

(10) Tsen, A. W.; Hovden, R.; Wang, D.; Kim, Y. D.; Okamoto, J.; Spoth, K. A.; Liu, Y.; Lu, W.; Sun, Y.; Hone, J. C.; Kourkoutis, L. F.; Kim, P.; Pasupathy, A. N. Structure and Control of Charge Density Waves in Two-Dimensional 1T-$TaS_2$. *Proc. Natl. Acad. Sci.* **2015**, *112* (49), 15054–15059.

(11) Taheri, M.; Brown, J.; Rehman, A.; Sesing, N.; Kargar, F.; Salguero, T. T.; Rumyantsev, S.; Balandin, A. A. Electrical Gating of the Charge-Density-Wave Phases in Two-Dimensional h-BN/1T-$TaS_2$ Devices. *ACS Nano* **2022**, *16* (11), 18968–18977.

(12) Yoshida, M.; Gokuden, T.; Suzuki, R.; Nakano, M.; Iwasa, Y. Current Switching of Electronic Structures in Two-Dimensional 1T-$TaS_2$ Crystals. *Phys. Rev. B* **2017**, *95* (12), 121405.

(13) Yang, Q.; Shi, W.; Zhong, Z.; Li, X.; Li, Y.; Meng, X.; Wang, J.; Chu, J.; Huang, H. Current-Driven to Thermally Driven Multistep Phase Transition of Charge Density Wave Order in 1T-$TaS_2$. *Nano Lett.* **2024**, *24* (51), 16417–16425.

(14) Stojchevska, L.; Vaskivskyi, I.; Mertelj, T.; Kusar, P.; Svetin, D.; Brazovskii, S.; Mihailovic, D. Ultrafast Switching to a Stable Hidden Quantum State in an Electronic Crystal. *Science (80-.).* **2014**, *344* (6180), 177–180.

(15) Vaskivskyi, I.; Gospodaric, J.; Brazovskii, S.; Svetin, D.; Sutar, P.; Goreshnik, E.; Mihailovic, I. A.; Mertelj, T.; Mihailovic, D. Controlling the Metal-to-Insulator Relaxation of the Metastable Hidden Quantum State in 1T-$TaS_2$. *Sci. Adv.* **2015**, *1* (6).

(16) Lacinska, E. M.; Furman, M.; Binder, J.; Lutsyk, I.; Kowalczyk, P. J.; Stepniewski, R.; Wysmolek, A. Raman Optical Activity of 1T-$TaS_2$. *Nano Lett.* **2022**, *22* (7), 2835–2842.

(17) Stahl, Q.; Kusch, M.; Heinsch, F.; Garbarino, G.; Kretzschmar, N.; Hanff, K.; Rossnagel, K.; Geck, J.; Ritschel, T. Collapse of Layer Dimerization in the Photo-Induced Hidden State of 1T-$TaS_2$. *Nat. Commun.* **2020**, *11* (1), 1247.

(18) de la Torre, A.; Wang, Q.; Masoumi, Y.; Campbell, B.; Riffle, J. V.; Balasundaram, D.; Vora, P. M.; Ruff, J. P. C.; Fiete, G. A.; Hollen, S. M.; Plumb, K. W. Dynamic Phase Transition in 1T-$TaS_2$ via a Thermal Quench. *Nat. Phys.* **2025**, *21* (8), 1267–1274.

(19) Ma, L.; Ye, C.; Yu, Y.; Lu, X. F.; Niu, X.; Kim, S.; Feng, D.; Tománek, D.; Son, Y.-W.; Chen, X. H.; Zhang, Y. A Metallic Mosaic Phase and the Origin of Mott-Insulating State in 1T-$TaS_2$. *Nat. Commun.* **2016**, *7* (1), 10956.

(20) Bu, K.; Zhang, W.; Fei, Y.; Wu, Z.; Zheng, Y.; Gao, J.; Luo, X.; Sun, Y.-P.; Yin, Y. Possible Strain Induced Mott Gap Collapse in 1T-$TaS_2$. *Commun. Phys.* **2019**, *2* (1), 146.

(21) Wang, B.; Liu, Y.; Luo, X.; Ishigaki, K.; Matsubayashi, K.; Lu, W.; Sun, Y.; Cheng, J.; Uwatoko, Y. Universal Phase Diagram of Superconductivity and Charge Density Wave versus High Hydrostatic Pressure in Pure and Se-Doped 1T−$TaS_2$. *Phys. Rev. B* **2018**, *97* (22), 220504.

(22) Martino, E.; Pisoni, A.; Ćirić, L.; Arakcheeva, A.; Berger, H.; Akrap, A.; Putzke, C.; Moll, P. J. W.; Batistić, I.; Tutiš, E.; Forró, L.; Semeniuk, K. Preferential Out-of-Plane Conduction and Quasi-One-Dimensional Electronic States in Layered 1T-$TaS_2$. *npj 2D*

*Mater. Appl.* **2020**, *4* (1), 7.

(23) Liu, Y.; Ang, R.; Lu, W. J.; Song, W. H.; Li, L. J.; Sun, Y. P. Superconductivity Induced by Se-Doping in Layered Charge-Density-Wave System 1T-$TaS_{2-x}Se_x$. *Appl. Phys. Lett.* **2013**, *102* (19).

(24) Yoshida, M.; Zhang, Y.; Ye, J.; Suzuki, R.; Imai, Y.; Kimura, S.; Fujiwara, A.; Iwasa, Y. Controlling Charge-Density-Wave States in Nano-Thick Crystals of 1T-$TaS_2$. *Sci. Rep.* **2014**, *4* (1), 7302.

(25) Vaskivskyi, I.; Mihailovic, I. A.; Brazovskii, S.; Gospodaric, J.; Mertelj, T.; Svetin, D.; Sutar, P.; Mihailovic, D. Fast Electronic Resistance Switching Involving Hidden Charge Density Wave States. *Nat. Commun.* **2016**, *7* (1), 11442.

(26) Huh, W.; Lee, D.; Lee, C. Memristors Based on 2D Materials as an Artificial Synapse for Neuromorphic Electronics. *Adv. Mater.* **2020**, *32* (51).

(27) Khitun, A.; Liu, G.; Balandin, A. A. Two-Dimensional Oscillatory Neural Network Based on Room-Temperature Charge-Density-Wave Devices. *IEEE Trans. Nanotechnol.* **2017**, *16* (5), 860–867.

(28) Yoshida, M.; Suzuki, R.; Zhang, Y.; Nakano, M.; Iwasa, Y. Memristive Phase Switching in Two-Dimensional 1T-$TaS_2$ Crystals. *Sci. Adv.* **2015**, *1* (9).

(29) Mohammadzadeh, A.; Baraghani, S.; Yin, S.; Kargar, F.; Bird, J. P.; Balandin, A. A. Evidence for a Thermally Driven Charge-Density-Wave Transition in 1T-$TaS_2$ Thin-Film Devices: Prospects for GHz Switching Speed. *Appl. Phys. Lett.* **2021**, *118* (9).

(30) Liu, G.; Debnath, B.; Pope, T. R.; Salguero, T. T.; Lake, R. K.; Balandin, A. A. A Charge-Density-Wave Oscillator Based on an Integrated Tantalum Disulfide–Boron Nitride–Graphene Device Operating at Room Temperature. *Nat. Nanotechnol.* **2016**, *11* (10), 845–

850.

(31) Zhu, C.; Chen, Y.; Liu, F.; Zheng, S.; Li, X.; Chaturvedi, A.; Zhou, J.; Fu, Q.; He, Y.; Zeng, Q.; Fan, H. J.; Zhang, H.; Liu, W.-J.; Yu, T.; Liu, Z. Light-Tunable 1T-$TaS_2$ Charge-Density-Wave Oscillators. *ACS Nano* **2018**, *12* (11), 11203–11210.

(32) Sun, X.; Xiao, K.; Wei, Y.; Mo, W.; Zhang, L.; Tian, S.; Pan, X.; Yang, Y.; Lan, S.; Zhang, Y.; Hu, Z.; Zhang, K.; Han, L.; Wang, F.; Chen, X.; Wang, L.; Hu, W. Reconfigurable Terahertz Optoelectronic Logic through Charge-Density-Wave Phase Engineering. *Nat. Commun.* **2025**, *16* (1), 4736.

(33) Kovalska, E.; Roy, P. K.; Antonatos, N.; Mazanek, V.; Vesely, M.; Wu, B.; Sofer, Z. Photocatalytic Activity of Twist-Angle Stacked 2D $TaS_2$. *npj 2D Mater. Appl.* **2021**, *5* (1), 68.

(34) Kratochvilova, M.; Hillier, A. D.; Wildes, A. R.; Wang, L.; Cheong, S.-W.; Park, J.-G. The Low-Temperature Highly Correlated Quantum Phase in the Charge-Density-Wave 1T-$TaS_2$ Compound. *npj Quantum Mater.* **2017**, *2* (1), 42.

(35) Geremew, A. K.; Kargar, F.; Zhang, E. X.; Zhao, S. E.; Aytan, E.; Bloodgood, M. A.; Salguero, T. T.; Rumyantsev, S.; Fedoseyev, A.; Fleetwood, D. M.; Balandin, A. A. Proton-Irradiation-Immune Electronics Implemented with Two-Dimensional Charge-Density-Wave Devices. *Nanoscale* **2019**, *11* (17), 8380–8386.

(36) Liu, G.; Zhang, E. X.; Liang, C. D.; Bloodgood, M. A.; Salguero, T. T.; Fleetwood, D. M.; Balandin, A. A. Total-Ionizing-Dose Effects on Threshold Switching in 1T-$TaS_2$ Charge Density Wave Devices. *IEEE Electron Device Lett.* **2017**, *38* (12), 1724–1727.

(37) Altvater, M. A.; Tilak, N.; Rao, S.; Li, G.; Won, C.-J.; Cheong, S.-W.; Andrei, E. Y. Charge Density Wave Vortex Lattice Observed in Graphene-Passivated 1T-$TaS_2$ by Ambient

Scanning Tunneling Microscopy. *Nano Lett.* **2021**, *21* (14), 6132–6138.

(38) Chamlagain, B.; Cui, Q.; Paudel, S.; Cheng, M. M.-C.; Chen, P.-Y.; Zhou, Z. Thermally Oxidized 2D $TaS_2$ as a High-k Gate Dielectric for $MoS_2$ Field-Effect Transistors. *2D Mater.* **2017**, *4* (3), 031002.

(39) Martincová, J.; Otyepka, M.; Lazar, P. Oxidation of Metallic Two-Dimensional Transition Metal Dichalcogenides: 1T-$MoS_2$ and 1T-$TaS_2$. *2D Mater.* **2020**, *7* (4), 045005.

(40) Kim, K.-T.; Kim, T.; Jeong, Y.; Park, S.; Kim, J.; Cho, H.; Cha, S.-K.; Kim, Y.-S.; Bae, H.; Yi, Y.; Im, S. Self-Assembled $TaO_x$/2H-$TaS_2$ as a van Der Waals Platform of a Multilevel Memristor Circuit Integrated with a $\beta$-$Ga_2O_3$ Transistor. *ACS Nano* **2023**, *17* (4), 3666–3675.

(41) Shin, H.; Song, Y.; Lee, K.; Lee, J.; Choi, H.; Ali, N.; Lee, D.; Kim, G.-H.; Choi, M. S.; Kang, B.; Yoo, W. J. Highly Reliable $MoS_2$ Flash Memory with Ultrathin $TaO_x$ Tunneling Layer Formed via Partial Oxidation of $TaS_2$ Floating Gate. *ACS Nano* **2025**, *19* (43), 38097–38107.

(42) Guan, K.; Dai, H.; Sun, F.; Gou, X.; Liu, L.; Wang, Y.; Zhou, W.; Xia, Y.; Zhang, C.; Wang, X.; Zhang, T. Partially Oxidized $TaS_2$ as a High-Quality Gate Stack for Two-Dimensional Transistors. *Nano Lett.* **2025**, *25* (51), 17819–17826.

(43) Zhao, R.; Grisafe, B.; Ghosh, R. K.; Holoviak, S.; Wang, B.; Wang, K.; Briggs, N.; Haque, A.; Datta, S.; Robinson, J. Two-Dimensional Tantalum Disulfide: Controlling Structure and Properties via Synthesis. *2D Mater.* **2018**, *5* (2), 025001.

(44) Femi-Oyetoro, J.; Yao, K.; Hathaway, E.; Jiang, Y.; Ojo, I.; Squires, B.; Neogi, A.; Cui, J.; Philipose, U.; Gadiyaram, N. K.; Zhou, W.; Perez, J. Structural Stability of Bilayer $MoS_2$ in Ambient Air. *Adv. Mater. Interfaces* **2021**, *8* (19).

(45) Li, Q.; Zhou, Q.; Shi, L.; Chen, Q.; Wang, J. Recent Advances in Oxidation and Degradation Mechanisms of Ultrathin 2D Materials under Ambient Conditions and Their Passivation Strategies. *J. Mater. Chem. A* **2019**, *7* (9), 4291–4312.

(46) Gao, J.; Li, B.; Tan, J.; Chow, P.; Lu, T.-M.; Koratkar, N. Aging of Transition Metal Dichalcogenide Monolayers. *ACS Nano* **2016**, *10* (2), 2628–2635.

(47) Lutsyk, I.; Szalowski, K.; Krukowski, P.; Dabrowski, P.; Rogala, M.; Kozlowski, W.; Le Ster, M.; Piskorski, M.; Kowalczyk, D. A.; Rys, W.; Dunal, R.; Nadolska, A.; Toczek, K.; Przybysz, P.; Lacinska, E.; Binder, J.; Wysmolek, A.; Olszowska, N.; Kolodziej, J. J.; Gmitra, M.; Hattori, T.; Kuwahara, Y.; Bian, G.; Chiang, T.-C.; Kowalczyk, P. J. Influence of Structural Defects on Charge Density Waves in 1T-$TaS_2$. *Nano Res.* **2023**, *16* (8), 11528–11539.

(48) Hellmann, S.; Sohrt, C.; Beye, M.; Rohwer, T.; Sorgenfrei, F.; Marczynski-Bühlow, M.; Kalläne, M.; Redlin, H.; Hennies, F.; Bauer, M.; Föhlisch, A.; Kipp, L.; Wurth, W.; Rossnagel, K. Time-Resolved x-Ray Photoelectron Spectroscopy at FLASH. *New J. Phys.* **2012**, *14* (1), 013062.

(49) Hughes, H. P.; Scarfe, J. A. Site Specific Photohole Screening in a Charge Density Wave. *Phys. Rev. Lett.* **1995**, *74* (15), 3069–3072.

(50) Tilak, N.; Altvater, M.; Hung, S.-H.; Won, C.-J.; Li, G.; Kaleem, T.; Cheong, S.-W.; Chung, C.-H.; Jeng, H.-T.; Andrei, E. Y. Proximity Induced Charge Density Wave in a Graphene/1T-$TaS_2$ Heterostructure. *Nat. Commun.* **2024**, *15* (1), 8056.

(51) Tong, Y.; Tang, H.; Yang, Y. Structural and Electronic Properties of $Ta_2O_5$ with One Formula Unit. *Comput. Mater. Sci.* **2023**, *230*, 112482.

(52) Lee, J.; Lu, W.; Kioupakis, E. Electronic Properties of Tantalum Pentoxide Polymorphs

from First-Principles Calculations. *Appl. Phys. Lett.* **2014**, *105* (20).

(53) Nečas, D.; Klapetek, P. Gwyddion: An Open-Source Software for SPM Data Analysis. *Open Phys.* **2012**, *10* (1), 181–188.

(54) Horcas, I.; Fernández, R.; Gómez-Rodríguez, J. M.; Colchero, J.; Gómez-Herrero, J.; Baro, A. M. WSXM: A Software for Scanning Probe Microscopy and a Tool for Nanotechnology. *Rev. Sci. Instrum.* **2007**, *78* (1).

(55) Szlachetko, J.; Szade, J.; Beyer, E.; Błachucki, W.; Ciochoń, P.; Dumas, P.; Freindl, K.; Gazdowicz, G.; Glatt, S.; Guła, K.; Hormes, J.; Indyka, P.; Klonecka, A.; Kołodziej, J.; Kołodziej, T.; Korecki, J.; Korecki, P.; Kosiorowski, F.; Kosowska, K.; Kowalski, G.; Kozak, M.; Kozioł, P.; Kwiatek, W.; Liberda, D.; Lichtenberg, H.; Madej, E.; Mandziak, A.; Marendziak, A.; Matlak, K.; Maximenko, A.; Nita, P.; Olszowska, N.; Panaś, R.; Partyka-Jankowska, E.; Piszak, M.; Prange, A.; Rawski, M.; Roman, M.; Rosmus, M.; Sikora, M.; Sławek, J.; Sobol, T.; Sowa, K.; Spiridis, N.; Stępień, J.; Szczepanik, M.; Ślęzak, M.; Ślęzak, T.; Tyliszczak, T.; Ważny, G.; Wiechecki, J.; Wilgocka-Ślęzak, D.; Wolanin, B.; Wróbel, P.; Wróbel, T.; Zając, M.; Wawrzyniak, A.; Stankiewicz, M. SOLARIS National Synchrotron Radiation Centre in Krakow, Poland. *Eur. Phys. J. Plus* **2023**, *138* (1), 10.

(56) Fairley, N.; Fernandez, V.; Richard-Plouet, M.; Guillot-Deudon, C.; Walton, J.; Smith, E.; Flahaut, D.; Greiner, M.; Biesinger, M.; Tougaard, S.; Morgan, D.; Baltrusaitis, J. Systematic and Collaborative Approach to Problem Solving Using X-Ray Photoelectron Spectroscopy. *Appl. Surf. Sci. Adv.* **2021**, *5*, 100112.

(57) Kilcoyne, A. L. D.; Tyliszczak, T.; Steele, W. F.; Fakra, S.; Hitchcock, P.; Franck, K.; Anderson, E.; Harteneck, B.; Rightor, E. G.; Mitchell, G. E.; Hitchcock, A. P.; Yang, L.;

Warwick, T.; Ade, H. Interferometer-Controlled Scanning Transmission X-Ray Microscopes at the Advanced Light Source. *J. Synchrotron Radiat.* **2003**, *10* (2), 125–136.

(58) Giannozzi, P.; Baroni, S.; Bonini, N.; Calandra, M.; Car, R.; Cavazzoni, C.; Ceresoli, D.; Chiarotti, G. L.; Cococcioni, M.; Dabo, I.; Dal Corso, A.; de Gironcoli, S.; Fabris, S.; Fratesi, G.; Gebauer, R.; Gerstmann, U.; Gougoussis, C.; Kokalj, A.; Lazzeri, M.; Martin-Samos, L.; Marzari, N.; Mauri, F.; Mazzarello, R.; Paolini, S.; Pasquarello, A.; Paulatto, L.; Sbraccia, C.; Scandolo, S.; Sclauzero, G.; Seitsonen, A. P.; Smogunov, A.; Umari, P.; Wentzcovitch, R. M. QUANTUM ESPRESSO: A Modular and Open-Source Software Project for Quantum Simulations of Materials. *J. Phys. Condens. Matter* **2009**, *21* (39), 395502.

(59) Giannozzi, P.; Andreussi, O.; Brumme, T.; Bunau, O.; Buongiorno Nardelli, M.; Calandra, M.; Car, R.; Cavazzoni, C.; Ceresoli, D.; Cococcioni, M.; Colonna, N.; Carnimeo, I.; Dal Corso, A.; de Gironcoli, S.; Delugas, P.; DiStasio, R. A.; Ferretti, A.; Floris, A.; Fratesi, G.; Fugallo, G.; Gebauer, R.; Gerstmann, U.; Giustino, F.; Gorni, T.; Jia, J.; Kawamura, M.; Ko, H.-Y.; Kokalj, A.; Küçükbenli, E.; Lazzeri, M.; Marsili, M.; Marzari, N.; Mauri, F.; Nguyen, N. L.; Nguyen, H.-V.; Otero-de-la-Roza, A.; Paulatto, L.; Poncé, S.; Rocca, D.; Sabatini, R.; Santra, B.; Schlipf, M.; Seitsonen, A. P.; Smogunov, A.; Timrov, I.; Thonhauser, T.; Umari, P.; Vast, N.; Wu, X.; Baroni, S. Advanced Capabilities for Materials Modelling with Quantum ESPRESSO. *J. Phys. Condens. Matter* **2017**, *29* (46), 465901.

(60) Dal Corso, A. Pseudopotentials Periodic Table: From H to Pu. *Comput. Mater. Sci.* **2014**, *95*, 337–350.

(61) Kresse, G.; Joubert, D. From Ultrasoft Pseudopotentials to the Projector Augmented-Wave Method. *Phys. Rev. B* **1999**, *59* (3), 1758–1775.

(62) Perdew, J. P.; Burke, K.; Ernzerhof, M. Generalized Gradient Approximation Made Simple. *Phys. Rev. Lett.* **1996**, *77* (18), 3865–3868.

(63) Grimme, S. Semiempirical GGA-type Density Functional Constructed with a Long-range Dispersion Correction. *J. Comput. Chem.* **2006**, *27* (15), 1787–1799.

(64) Barone, V.; Casarin, M.; Forrer, D.; Pavone, M.; Sambi, M.; Vittadini, A. Role and Effective Treatment of Dispersive Forces in Materials: Polyethylene and Graphite Crystals as Test Cases. *J. Comput. Chem.* **2009**, *30* (6), 934–939.

(65) Bengtsson, L. Dipole Correction for Surface Supercell Calculations. *Phys. Rev. B* **1999**, *59* (19), 12301–12304.

Supporting Information for

# Thickness-Dependent Oxidation of $1T-TaS_2$

*Iaroslav Lutsyk*[1*‡], *Maciej Rogala*[1], *Karol Szalowski*[1], *Pawel Krukowski*[1], *Michal Piskorski*[1], *Witold Kozlowski*[1], *Wojciech Rys*[1], *Dorota A. Kowalczyk*[1], *Johannes Binder*[2], *Andrzej Wysmolek*[2], *Yuji Kuwahara*[3], *Tomasz Sobol*[4], *Barbara Wolanin*[4], *Edyta Beyer*[4], *Magda Szczepanik*[4], *Anna Mandziak*[4], *Krzysztof Matlak*[4], *Sylwia Smarzewska*[5], *Martin Gmitra*[6,7], *Pawel J. Kowalczyk*[1], *and Pawel Dabrowski*[1*‡]

[1]University of Lodz, Faculty of Physics and Applied Informatics, Department of Solid-State Physics, Pomorska 149/153, 90-236 Lodz, Poland

[2]Faculty of Physics, University of Warsaw, Pasteura 5, 02-093 Warsaw, Poland

[3]Department of Precision Engineering, Graduate School of Engineering, Osaka University, 2-1 Yamada-oka, Suita 565-0871, Japan

[4]Solaris National Synchrotron Radiation Centre, Czerwone Maki 98, 30-392 Krakow, Poland

[5]University of Lodz, Faculty of Chemistry, Department of Inorganic and Analytical Chemistry, ul. Tamka 12, 91-403 Lodz, Poland

[6]Pavol Jozef Šafárik University in Košice, Institute of Physics, Park Angelinum 9, 04001 Košice, Slovakia

[7]Slovak Academy of Sciences, Institute of Experimental Physics, Watsonova 1935/47, 04001 Košice, Slovakia

# CONTENTS

# 1. AFM and KPFM measurements of 1T-$TaS_2$ flakes.

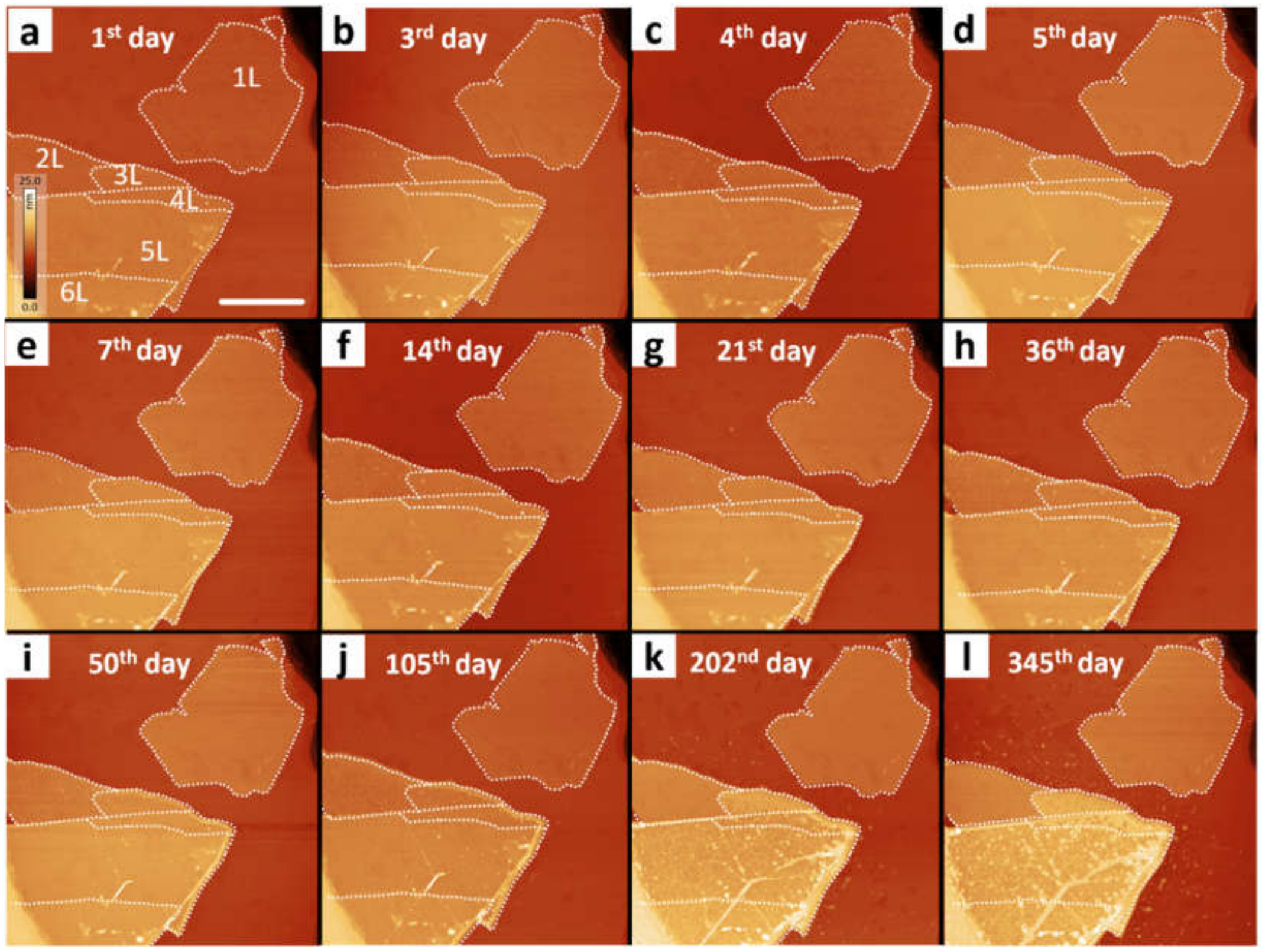

**Figure S1.** AFM measurements in the $1^{st}$ location of 1T-$TaS_2$ flakes of different thicknesses on BLG/SiC at RT for varying air-exposure times. Scale bars – 2 μm.

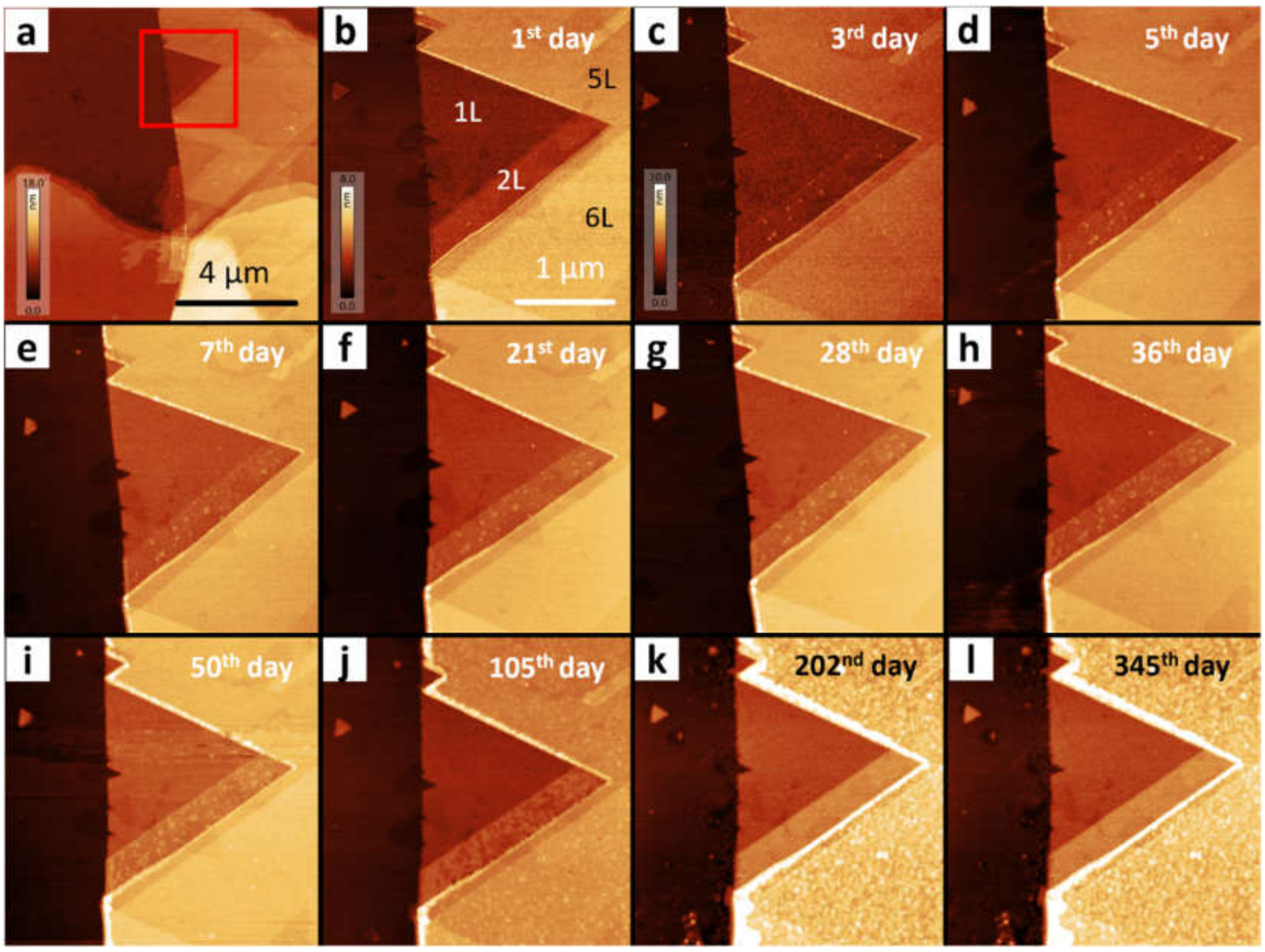

**Figure S2.** AFM measurements in the $2^{nd}$ location of $1T\text{-}TaS_2$ flakes of different thicknesses on BLG/SiC at RT for varying air-exposure times.

The RMS versus air exposure time plots (Figure S3a,b) were generated for two locations (see Figure S3d-g for the location corresponding to Figure S3a and Figure S2 for that of Figure S3b) and clearly demonstrate two trends: (I) The RMS value increases over time for FL 1T-$TaS_2$, reflecting the progressive development of oxide islands; (II) The RMS value also increases with the number of layers, consistent with the larger oxide islands observed on thicker flakes. These observations are consistent not only with the data presented in Figures 1e, S2l, S3g, but also with AFM and KPFM measurements obtained after nearly three years (2 years and 10 months) of air exposure for another sample (see Figure S4), which further confirms the correlation between flake thickness and oxide island size.

Unlike FL flakes, the initial RMS value for the 1L and 2L were higher but decreased in subsequent measurements. This reduction in RMS, followed by a slight increase over time (see Figure S3a,b), may reflect rapid surface restructuring during the early stages of air exposure (see Figures S1a-j and S2b-j), followed by a stabilization of the surface morphology at later time points (see Figures S1k,l and S2k,l).

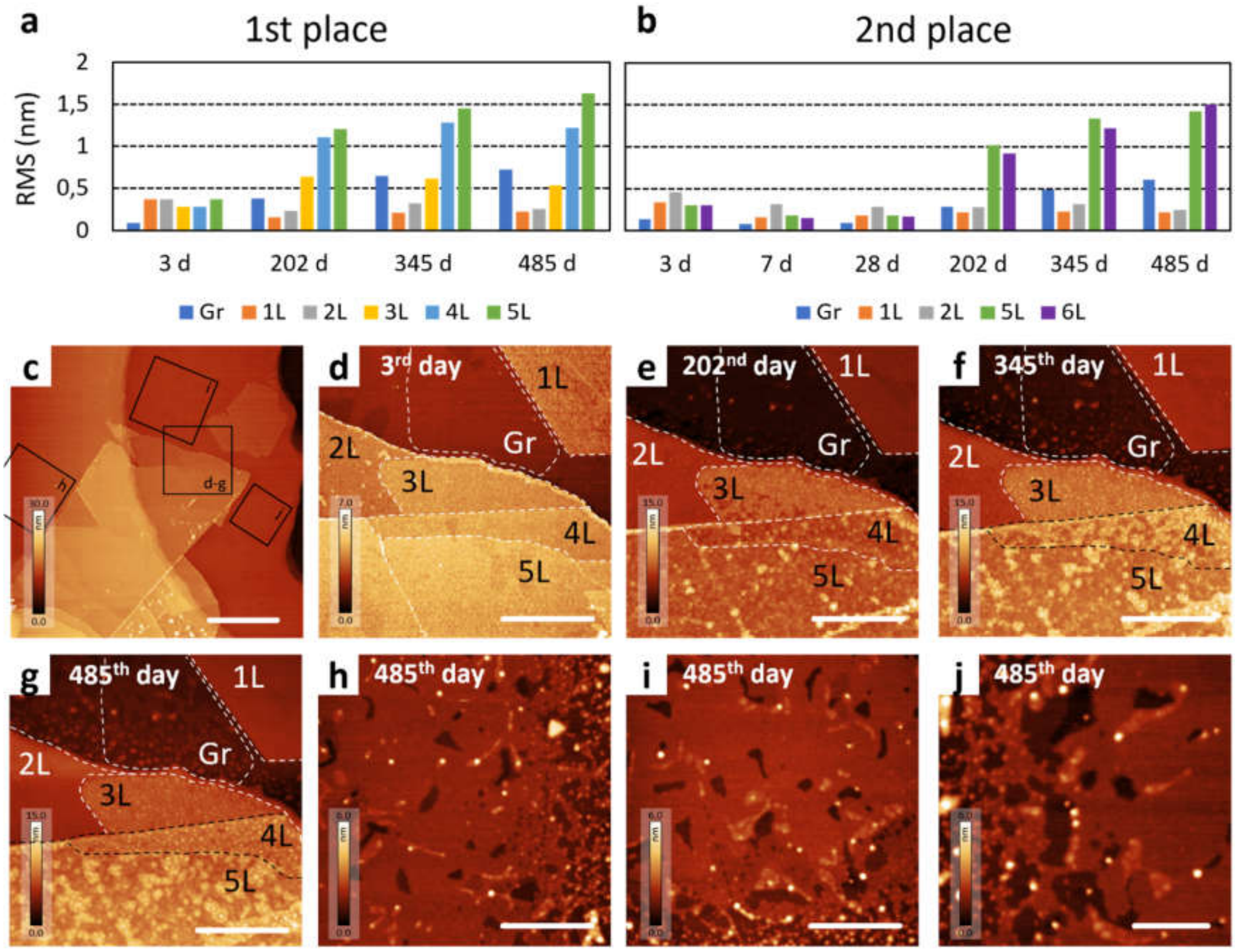

**Figure S3.** (a-b) RMS values extracted from AFM measurements of the $1^{st}$ and $2^{nd}$ locations of $1T\text{-}TaS_2$ flakes, corresponding to the areas shown in Figures S1 and S2, respectively. (c) AFM topography image of $1T\text{-}TaS_2$ flakes indicating the locations (pointed by black squares) where the detailed AFM scans in panels (d-j) were acquired.

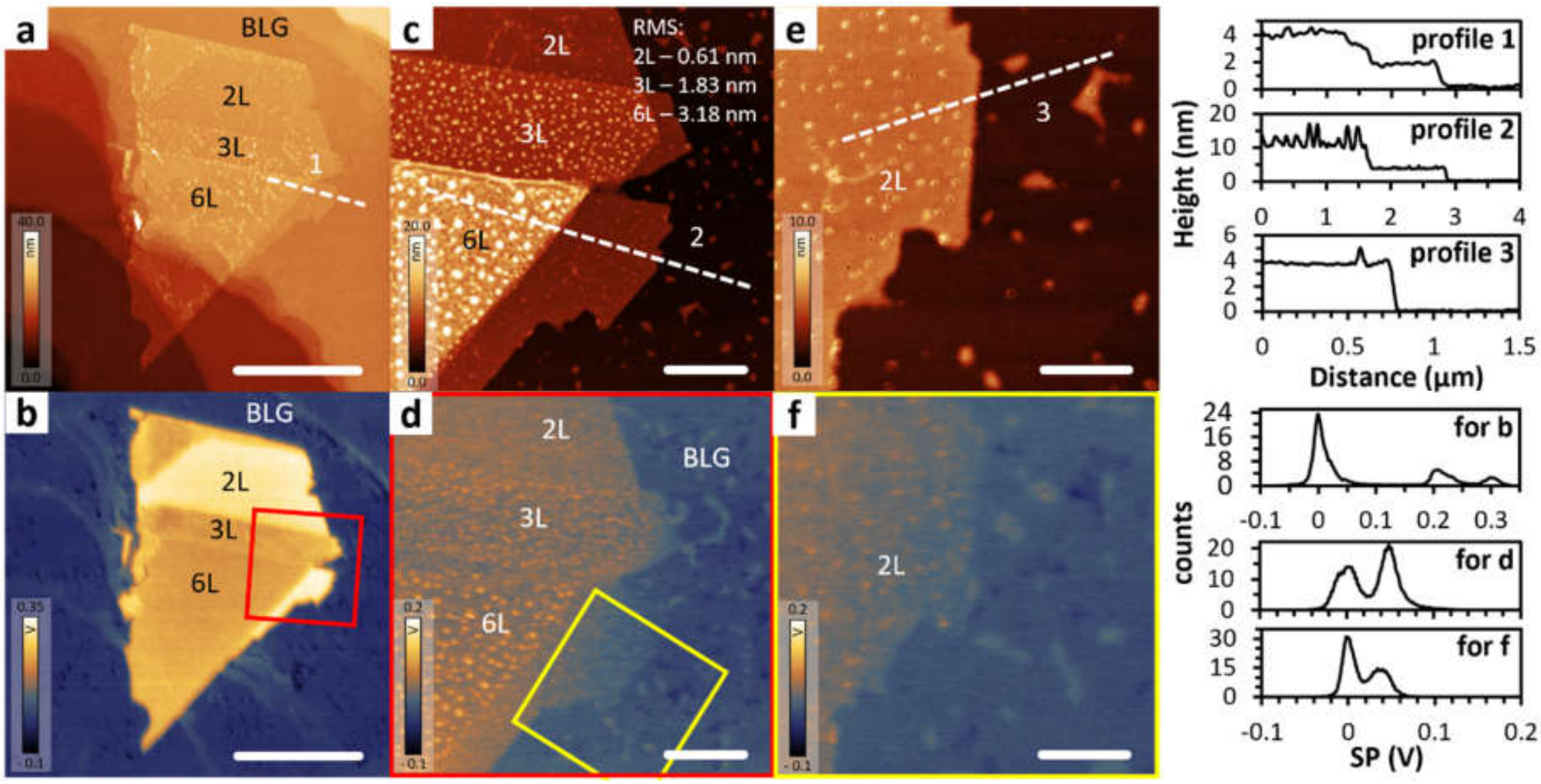

**Figure S4.** (a) AFM and (b) KPFM measurements in the $3^{rd}$ location of $1T\text{-}TaS_2$ flake, recorded at RT after mechanical exfoliation in an inert glovebox and subsequent 3-day exposure to air. Scale bars – 5 µm. The AFM height profile (1) and the SP histogram (for b) highlight the differences between thin (2L) and thicker (3–6L) $1T\text{-}TaS_2$ flakes. (c) AFM topography with height profile (2) and (d) the corresponding SP map with histogram (for d), recorded from the same flake (red rectangle in (b)) after long-term ambient exposure (2 years and 10 months). Scale bars – 1 µm. The yellow rectangle marks the 2L $1T\text{-}TaS_2$ region. (e) Zoomed AFM topography of the 2L flake shown in (d) with the corresponding height profile (3) and (f) the CPD map with histogram (for f). Scale bars – 0.5 µm.

The surface potential of the prepared samples was measured using KPFM. In this technique, the measured SP is directly related to the contact potential difference between the metallic AFM tip and the sample surface: $V_s=(\Phi_t-\Phi_s)/e$, where $\Phi_t$ is the work function of the AFM tip, $\Phi_s$ is the work function of the sample surface, and $e$ is the elementary charge.

KPFM detects the electrostatic interaction arising from the difference in work functions between the tip and the sample. An external voltage is applied to nullify this electrostatic force, and the required compensating voltage corresponds to the local surface potential. Therefore, under stable measurement conditions, SP contrast can be interpreted in terms of relative variations in local effective work function.

In our case (see Figures 1, 3, S4-6), KPFM enables comparison of the SP between 1T-$TaS_2$ flakes of different thicknesses, revealing differences related to their oxidation states and chemical modification. At the initial stage, a BLG substrate was used as a reference (zero level) due to its stable and characteristic surface potential.

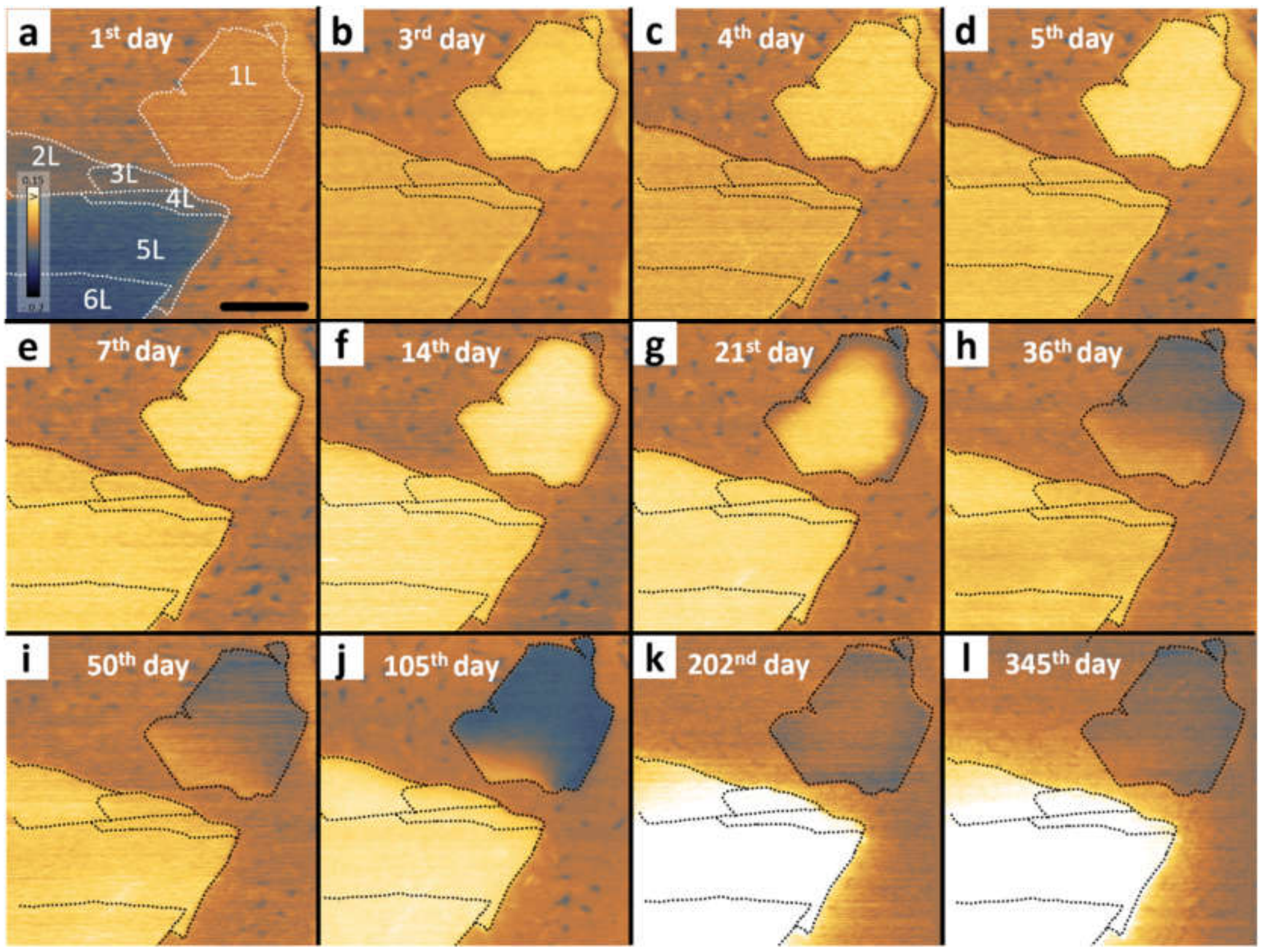

**Figure S5.** KPFM measurements in the $1^{st}$ location of $1T\text{-}TaS_2$ flakes of different thicknesses on a BLG/SiC substrate obtained at RT after different exposures in air. Scale bar – 2 μm.

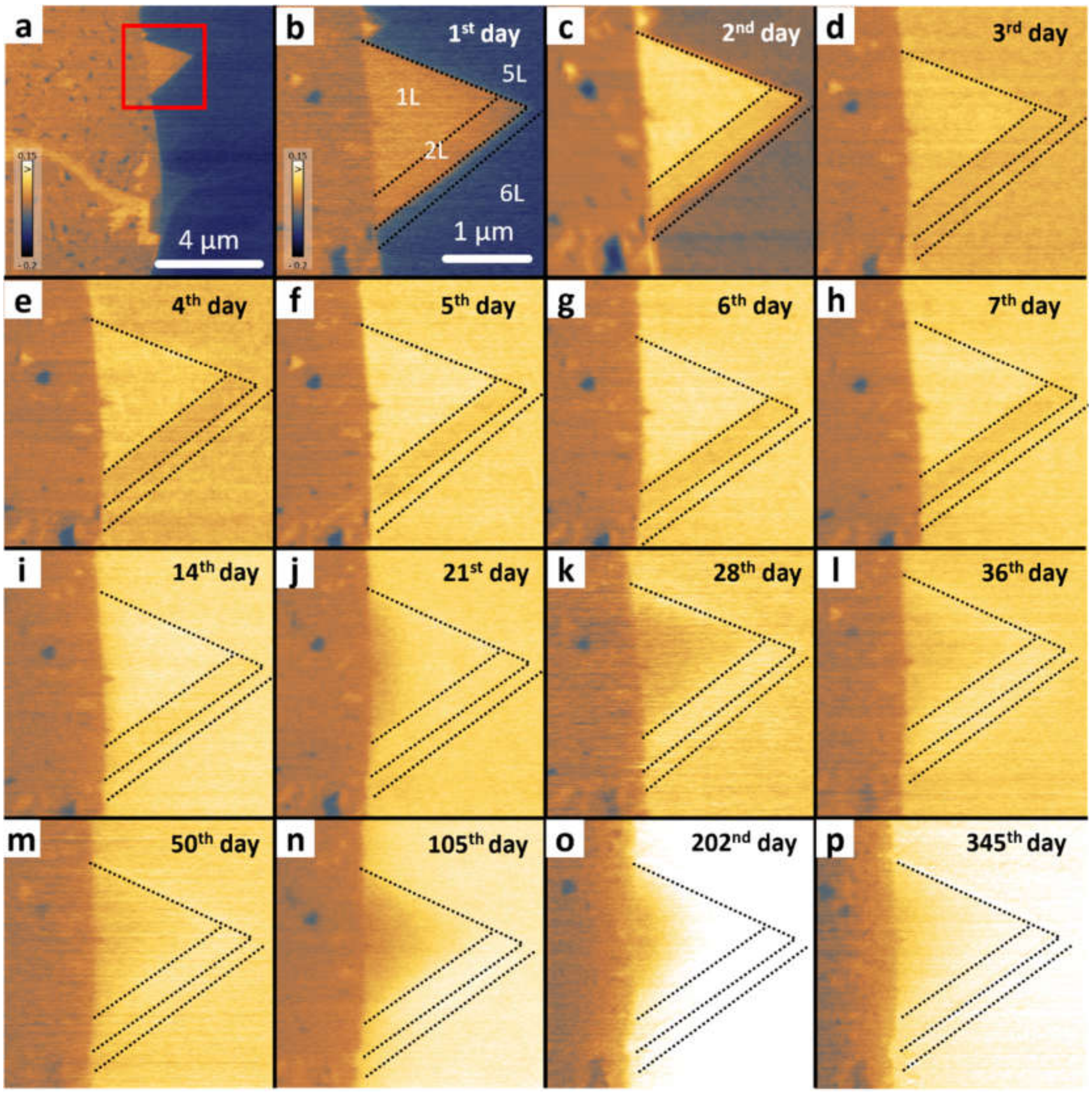

**Figure S6.** KPFM measurements in the $2^{nd}$ location of 1T-$TaS_2$ flakes of different thicknesses on a BLG/SiC substrate obtained at RT after different exposures in air.

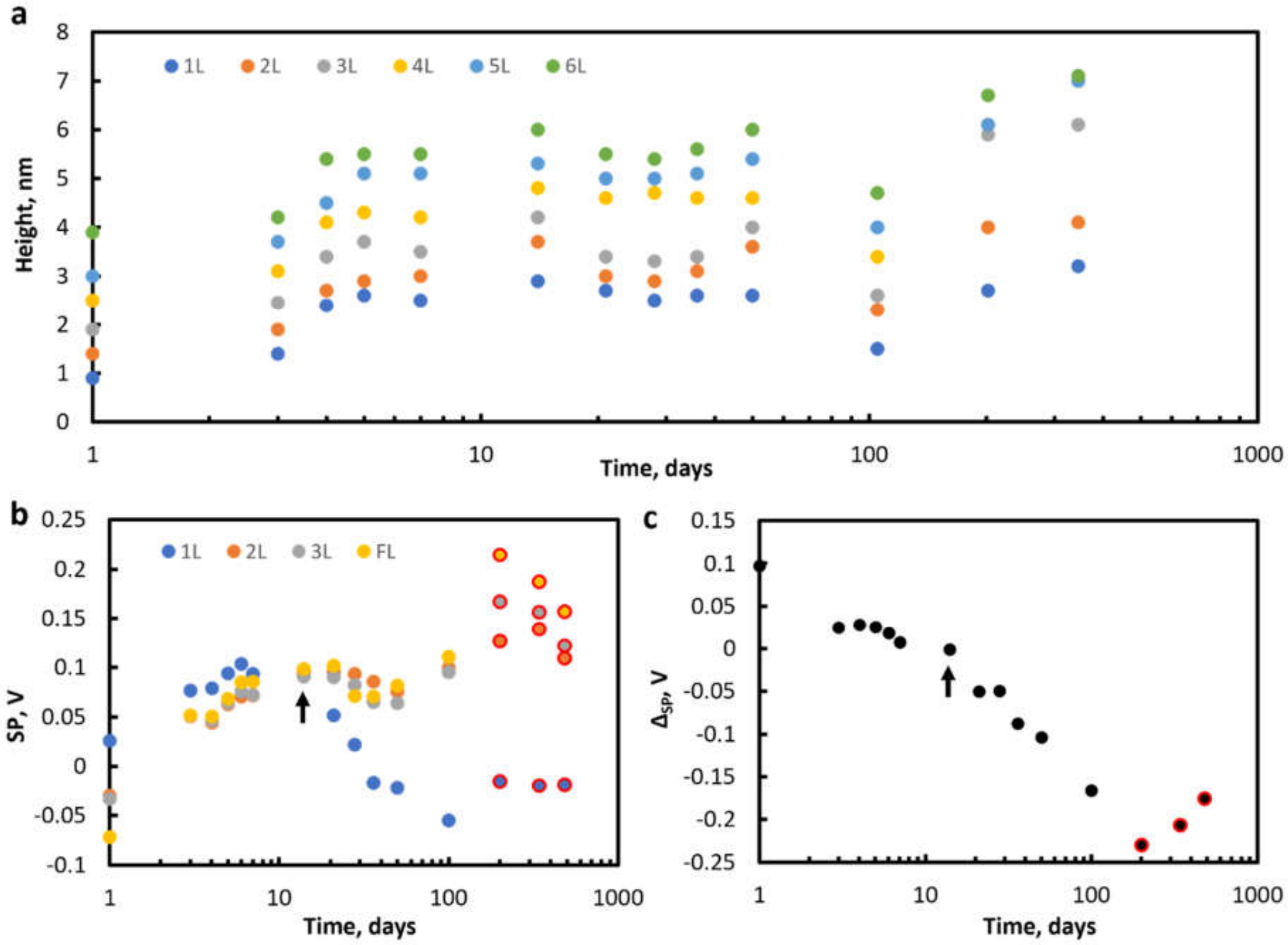

**Figure S7.** (a) Time evolution of the apparent AFM height of $1T\text{-}TaS_2$ regions with different layer numbers, measured at the $1^{st}$ location of $1T\text{-}TaS_2$ flakes (Figure S1). Data was extracted from AFM measurements shown in Figure S1. (b) Evolution of SP with time for flakes of different thicknesses at the same location. (c) Difference in SP between the monolayer (1L) and a thicker flake (FL), obtained from KPFM measurements shown in Figure S5. Red circles around the last three data points in panels (b) and (c) indicate measurements acquired after the onset of detectable graphene modification. The SP values in panel (b) should therefore be interpreted with caution due to changes in the reference substrate (BLG/SiC). The relative SP contrast shown in panel (c) is independent of a common reference offset but may still be influenced by local substrate modification.

## 2. Influence of 1T-$TaS_2$ oxidation on graphene substrate.

### Experimental observations

Long-term AFM measurements show that, in addition to the degradation of 1T-$TaS_2$ flakes, pronounced morphological changes develop in the surrounding BLG/SiC substrate after extended ambient exposure (Figures 1d,e and S3h-j). These substrate changes become clearly discernible only at late stages of aging (typically after ~200 days in air; Figure S3e) and continue to evolve at later times (Figure S3f-j).

In the immediate vicinity of FL 1T-$TaS_2$ flakes, graphene exhibits nanoscale pits/depressions and irregular island-like features that are absent in regions far from the flakes (Figure S3d-j). The progression of these features is accompanied by a measurable increase in graphene RMS roughness (Figure S3a,b).

Importantly, KPFM maps reveal local variations in SP that spatially correlate with the AFM-visible graphene features. This correlation indicates that the observed changes likely involve local electronic and/or chemical alteration of the graphene surface rather than purely topographic imaging artifacts. Notably, such graphene alteration is consistently observed near FL 1T-$TaS_2$ flakes, whereas graphene adjacent to 1L flakes remains largely unchanged even after similarly long exposure times.

### Possible Origin of Graphene Degradation

The strong spatial localization of graphene modification around FL 1T-$TaS_2$ flakes suggests that the effect is induced by processes associated with 1T-$TaS_2$ oxidation rather than by uniform, intrinsic aging of graphene on SiC alone. Nevertheless, the mechanisms discussed below should be viewed as a working interpretation based on the limited set of AFM/KPFM observations available in this study; other scenarios may also contribute and would require dedicated experiments (e.g., chemical mapping, spectroscopy, controlled-humidity studies) to unambiguously identify the dominant pathway.

A plausible chemical scenario is linked to the oxidation chemistry of sulfide TMDCs, where oxidation initiated at edges/defects can involve sulfur removal and the formation of volatile sulfur–oxygen species ($SO_x$), including $SO_2$, as discussed in prior studies.[1–3] In this context, the overall reaction can be represented schematically as:

$$TaS_2 + (2 + x/2)\ O_2 \rightarrow TaO_x + 2SO_2$$

Under ambient conditions, an adsorbed water layer may be present on graphene. Dissolution of $SO_2$ in this confined water layer can establish aqueous S (IV) acid-base equilibria involving hydrated $SO_2$, bisulfite, and sulfite species:

$$SO_2 + H_2O \rightleftharpoons H^+ + HSO_3^-$$

which can, to a small extent ($pK_{a2} = 7.2$),[4] further dissociate:

$$HSO_3^- \rightleftharpoons H^+ + SO_3^{2-}$$

In the presence of oxygen, slow, partial oxidation of sulfurous anions to sulfuric ones may occur:

$$2SO_3^{2-} + O_2 \rightarrow 2SO_4^{2-}$$

This step could potentially be catalyzed by one of the $TaS_2$ aging products – $Ta_2O_5$, an oxide that is similar to $V_2O_5$. It is worth noting that vanadium (V) oxide is the go-to catalyst used in sulfuric acid production, turning the $SO_2$ into $SO_3$ (although above ~400° C).[5,6] While $Ta_2O_5$ is known to exhibit catalytic activity,[7–9] there is, to the best of our knowledge, no evidence that it catalyzes $SO_2$ oxidation under ambient conditions. Any such role in our system should therefore be regarded as speculative and would require dedicated tests.

In the presence of oxidants, S (IV) species may be converted to sulfate (VI) species. A simplified stoichiometric representation is:

$$2HSO_3^- + O_2 \rightarrow 2HSO_4^-$$

$$HSO_4^- \rightleftharpoons H^+ + SO_4^{2-}$$

At the same time, the adsorbed water layer can capture $CO_2$ from the air, introducing a slightly acidic environment due to carbonic acid:

$$CO_2 + H_2O \rightleftharpoons H^+ + HCO_3^-$$

And further:

$$HCO_3^- \rightleftharpoons H^+ + CO_3^{2-}$$

Together, these processes could create an ultrathin, acidic, electrolyte-like environment enriched in protons and reactive anions ($HSO_3^-$, $SO_3^{2-}$, $SO_4^{2-}$). We hypothesize that such conditions, either directly, via electrochemical pathways, or indirectly by generating additional reactive species, lead to gradual graphene degradation. Also, the influence of transition metal compounds acting as a catalyst cannot be ruled out in some of the processes, with the main active candidate being $Ta_2O_5$, which is known to express catalytic activity.[7–9] Prior studies have shown that even a few monolayers of water on graphene can measurably modify its work function and facilitate electrochemical-like interfacial effects in the presence of ionic/acidic species.[10–12] Over long timescales, such a confined and chemically active microenvironment could promote slow, cumulative modification of graphene propagating from the defects and edges (functionalization/doping, interfacial contamination, or defect-assisted reactions), consistent with the SP contrast observed by KPFM.

A second contributing factor may be the intrinsic defect landscape of epitaxial graphene and local strain fields induced by thick 1T-$TaS_2$ flakes. Compared to a monolayer, FL flakes introduce stronger corrugation/step edges and may generate localized interfacial mismatch and strain gradients. Strain is known to alter the local electronic structure of graphene and can enhance its chemical reactivity, particularly near defects and domain boundaries.[13–16] In our system, such strain/defect-enhanced susceptibility could amplify the impact of the reactive chemical environment described above, leading to preferential graphene modification near FL flakes.

Finally, we note an important experimental limitation: AFM does not provide evidence for systematic modification of graphene under the 1T-$TaS_2$ flakes. Instead, the observable changes occur predominantly in graphene regions adjacent to flake edges, consistent with a scenario where oxidation products generated in the upper 1T-$TaS_2$ layers migrate toward the perimeter and interact with exposed graphene.

## Why degradation is absent near 1L 1T-$TaS_2$

The lack of comparable graphene modification near 1L 1T-$TaS_2$ may reflect (i) the smaller amount of Ta and S available to generate oxidation products, and (ii) the distinct oxidation pathway of the monolayer that does not involve pronounced surface breakdown and oxide-island formation. As a result, the local chemical load and interfacial reactivity near 1L flakes may remain insufficient to induce detectable graphene degradation.

## Implications

These observations demonstrate that oxidation of 1T-$TaS_2$ extends beyond the flake itself and can actively modify neighboring 2D layers within heterostructures, with direct implications for long-term device stability. Elucidating the relative contributions of chemical, electrochemical, and strain- or defect-assisted pathways represents an important direction for future investigation and will further clarify the interfacial processes governing heterostructure durability.

### 3. STXM measurements of the bulk 1T-$TaS_2$ flake.

In Figure S8a, the STXM absorbance image of a thicker 1T-$TaS_2$ flake (~20 – 30 nm) deposited on a $Si_3N_4$ membrane after 3 days of air exposure is shown (note that this sample differs from the ultrathin flake presented in Figure 2b-d in the main text). The image, acquired below the O K-edge, primarily reflects thickness contrast, with higher absorption observed in thicker regions.

The corresponding oxygen map (Figure S8b) reveals clear spatial variations in oxygen content across the flake. Local O K-edge spectra extracted from representative regions (Figure S8c) show a systematic increase in intensity with increasing flake thickness. The spectral shape is characteristic of oxygen bonded to transition metals and is consistent with the formation of tantalum oxide species.

Compared to the ultrathin flakes discussed in the main text, the increased thickness of this sample enables more reliable spectroscopic analysis. In particular, the O K-edge spectra more clearly demonstrate that the oxygen signal increases with local flake thickness, providing complementary evidence for the thickness-dependent distribution of oxygen-containing material observed in thinner 1T-$TaS_2$ flakes.

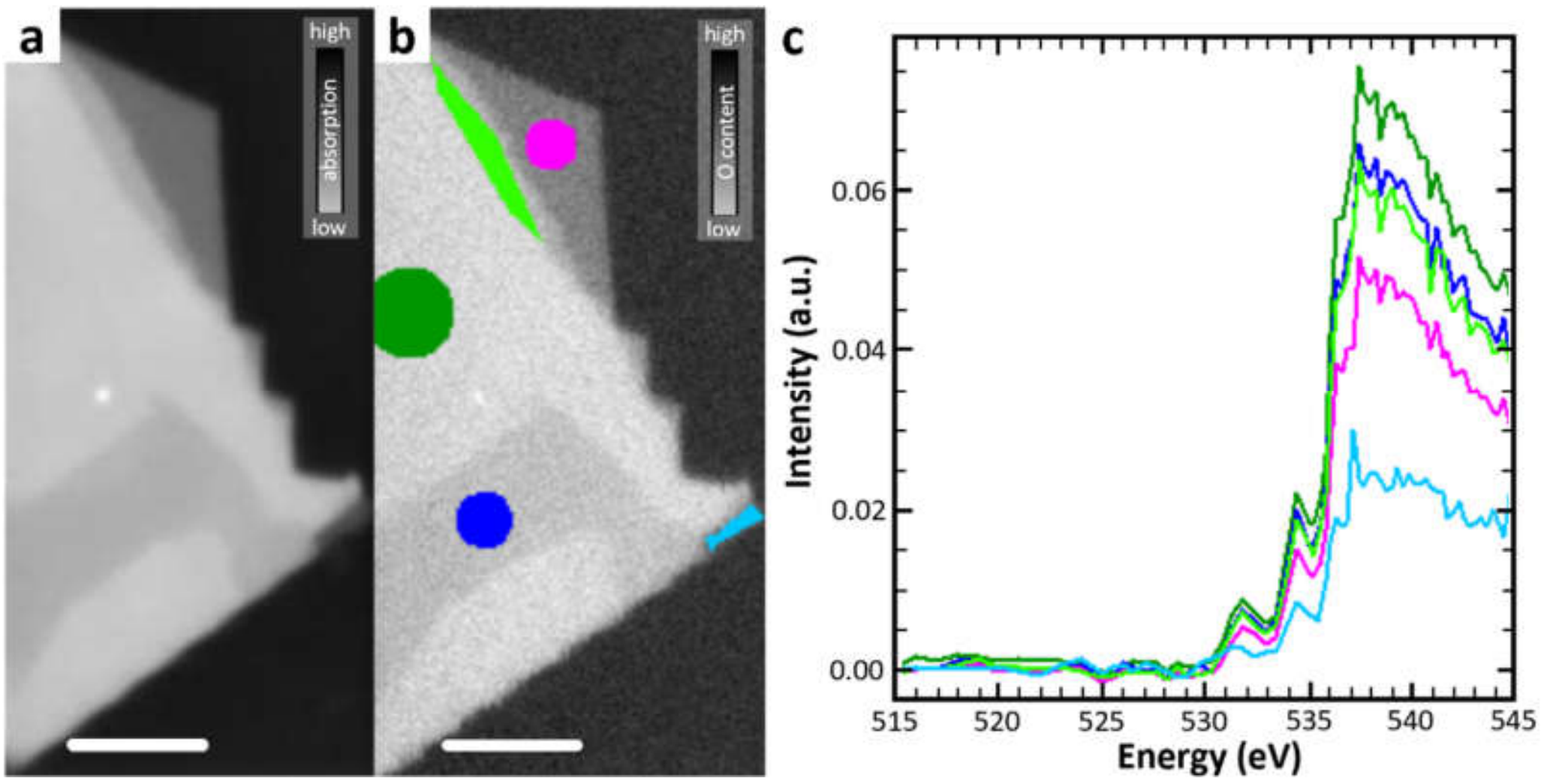

**Figure S8.** STXM characterization of an oxidized 1T-$TaS_2$ flake. (a) STXM absorbance image recorded below the O K-edge showing thickness contrast across the flake. Brighter regions correspond to higher X-ray absorption and therefore larger material thickness. (b) Oxygen distribution map acquired at the O K-edge highlighting spatial variations in oxygen content within the flake. Colored markers indicate regions from which local X-ray absorption spectra were extracted. Scale bars – 1 μm. (c) Local O K-edge X-ray absorption spectra obtained from the regions marked in panel (b). The spectra reveal variations in oxygen signal intensity across the flake, with thicker regions exhibiting stronger absorption, indicating a higher amount of oxidized material.

## 4. Removal of oxidized surface layers by STM scanning

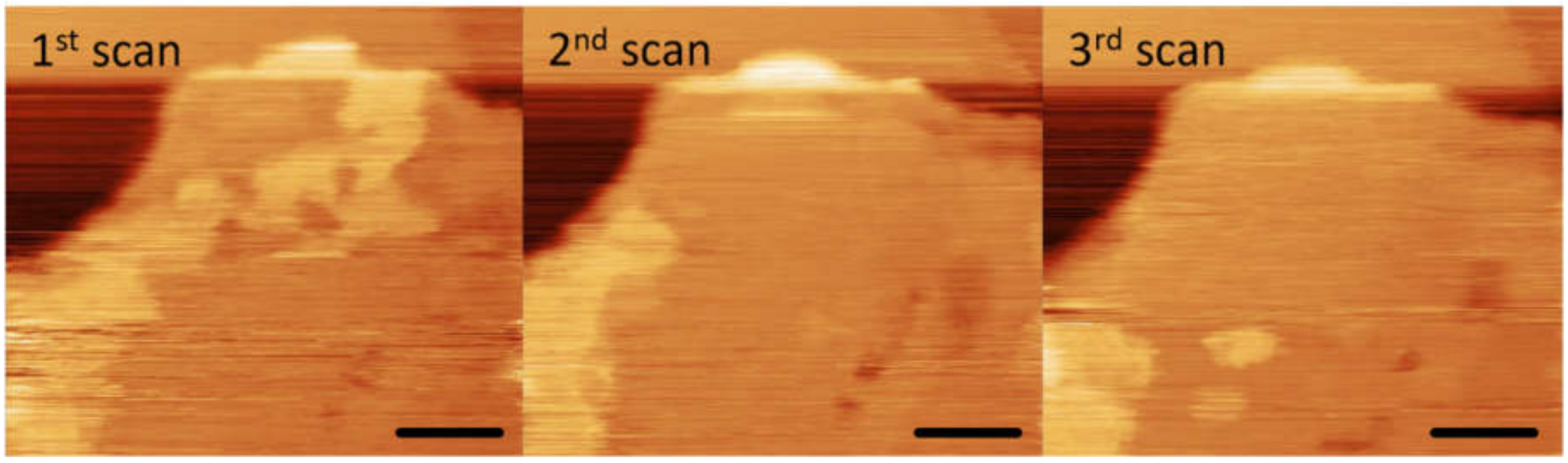

**Figure S9.** Surface modification of a 1T-$TaS_2$ flake. The STM scanning sequence, performed under UHV conditions, demonstrates the progressive removal of the oxidized region by the STM tip during repeated scans. Scale bars – 100 nm.

## 5. Oxidation dynamics of the STM-modified region after STM scanning

SP measurements over 31 days indicate that the modified region (as presented in Figures 3f-h, S10d-f, and Table S1) exhibits reoxidation behavior on a timescale comparable to the oxidation-induced SP evolution observed for the samples discussed in Figure 1. It is also noteworthy that the total SP value of the unmodified region in Figure 3h has decreased relative to graphene compared to the data in Figure 3g. This effect is consistent with observations from Figure 1 and is likely due to changes in the graphene substrate, which initially served as the reference material. Modification of the graphene surface, potentially associated with 1T-$TaS_2$ oxidation products, may have altered its SP, thereby affecting the reliability of graphene-referenced SP values.

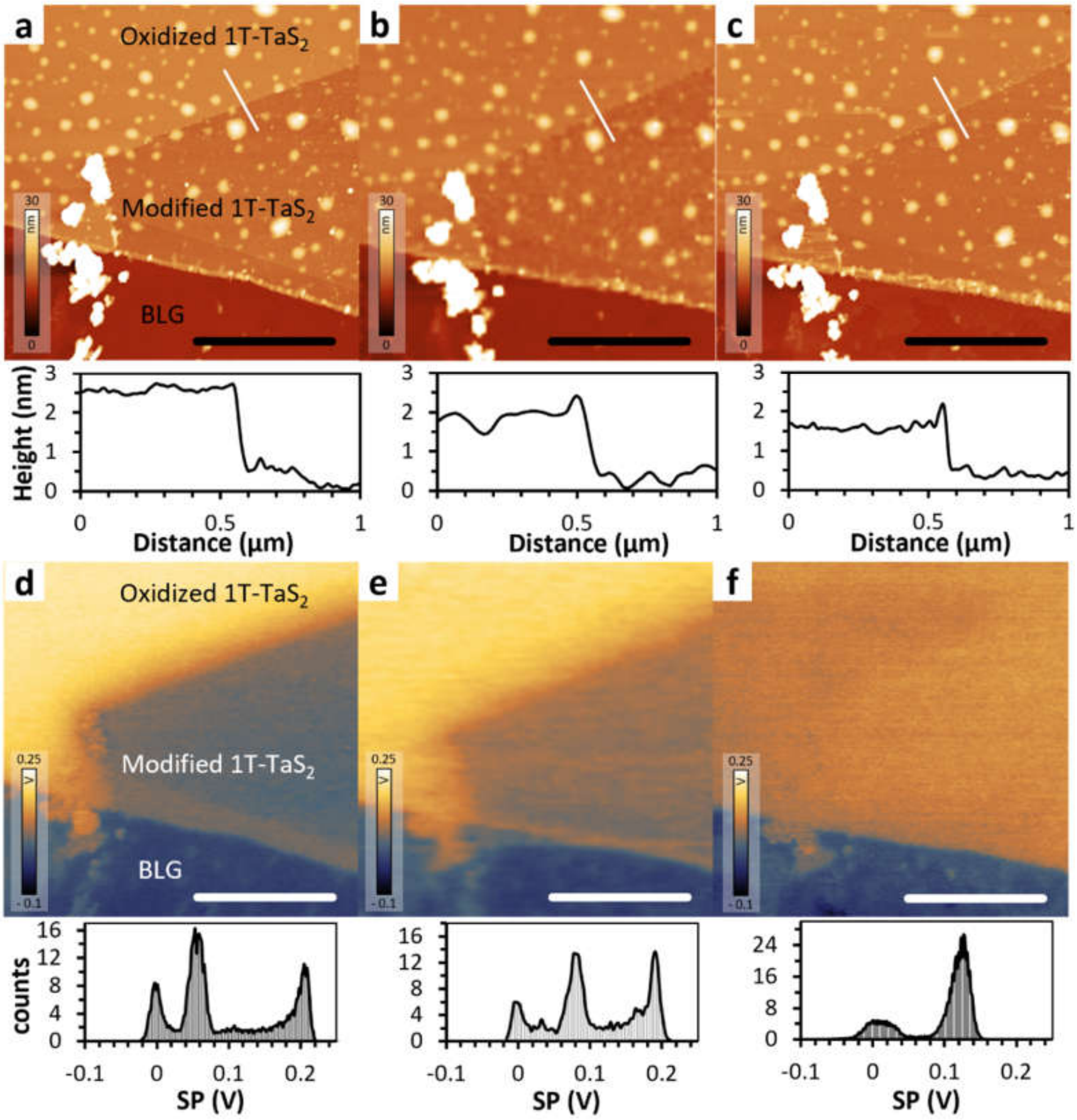

**Figure S10.** AFM and KPFM measurements of a 1T-$TaS_2$ flake on a graphene/SiC substrate, recorded at room temperature after STM-induced surface modifications, showing the contrast between oxidized and STM-modified 1T-$TaS_2$ regions. AFM topographies were acquired (a) after three days, (b) nine days, and (c) one month of atmospheric exposure, with corresponding local cross-sectional height profiles extracted along the white lines indicated in each AFM topography. SP maps were recorded (d) after three days, (e) nine days, and (f) one month of exposure, with the SP histograms for the modified regions shown below each map. Black and white scale bars – 5 μm.

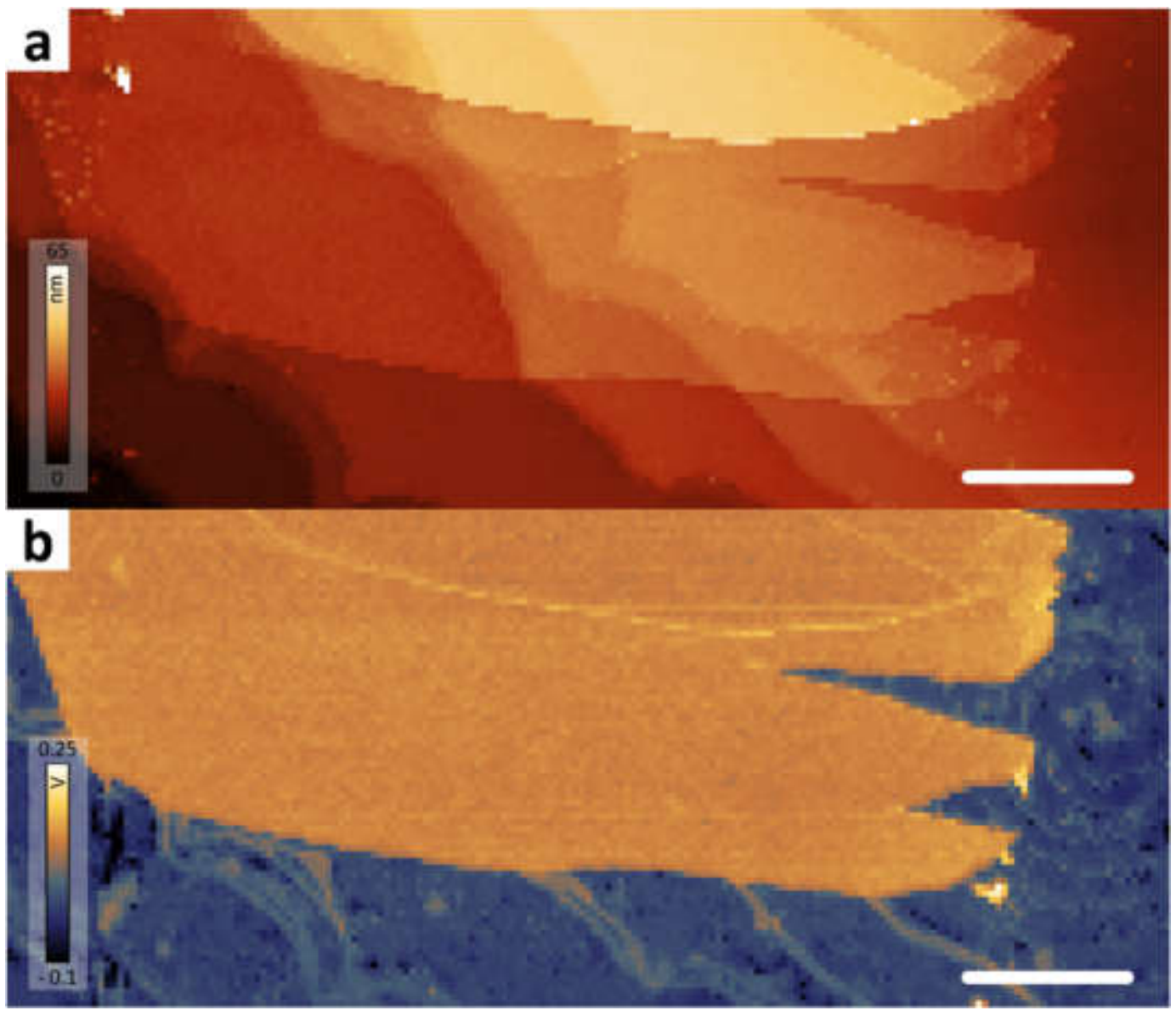

**Figure S11.** (a) AFM and (b) KPFM measurements of 1T-$TaS_2$ flakes after 3 days of air exposure. The measurements were performed at the same location where the STM scanning shown in Figure S10 was carried out. Scale bars – 5 µm.

| **Days** | | **Thickness, nm** | | **SP, V** | | |
|---|---|---|---|---|---|---|
| not mod | mod | not mod | mod | not mod | mod | Graphene |
| 1 | - | 5 (8L) | - | - | - | - |
| 3 | - | 5.5 | - | 0.12 (0.338) | - | 0 (0.2184) |
| 64 | 1 | 6 | 4.2 (7L) | - | - | - |
| 67 | 3 | 6.4 | 4.9 | 0.19 (0.4329) | 0.06 (0.3045) | 0 (0.2447) |
| 73 | 9 | 6.8 | 5.5 | 0.18 (0.4347) | 0.08 (0.3358) | 0 (0.2572) |
| 95 | 31 | 7.2 | 6.2 | 0.11 (0.5036) | 0.11 (0.5108) | 0 (0.3978) |

**Table S1.** The table summarizes the changes in height and surface potential of the $1T\text{-}TaS_2$ flake obtained from AFM and KPFM measurements presented in Figures 3, S10, and S11, recorded over a total period of 95 days of atmospheric exposure. On day 64, STM scanning was performed on a selected region of the flake, after which the sample was further exposed to air. In the table, values labeled 'not mod' correspond to measurements taken from regions unaffected by STM scanning, while values labeled 'mod' refer to data obtained from regions after the STM modification. The thickness values represent spatially averaged apparent AFM heights of the corresponding regions relative to the graphene substrate. Consequently, the differences between these values may deviate from the local step heights extracted from individual cross-sectional profiles shown in Figures 3f-h and S10a-c. SP values reported without parentheses are given relative to the graphene substrate used as a reference, whereas the values in parentheses represent the raw KPFM data obtained directly from the measurements.

## 6. DFT calculations

In order to provide theoretical grounds for the interpretation of the experimental results, we have performed DFT-based modelling of two groups of materials.

### $TaS_2$ and $TaS_2$/graphene

The first one was 1L 1T-$TaS_2$ (see Figure S12a-b) and $TaS_2$/graphene heterostructures (see Figures 4f,g and S12d-f) within a supercell approach (supercell $\sqrt{13} \times \sqrt{13}$ for 1T-$TaS_2$, describing the CDW, equivalent to a 5×5 supercell for graphene, which was strained by approximately 1.4 %). To simulate a two-dimensional system, a slab geometry with a vacuum layer of at least 14 Å was used. The atomic positions were fully optimized using a trust-radius-based Broyden-Fletcher-Goldfarb-Shanno (BFGS) quasi-Newton algorithm with a force convergence threshold of $10^{-4}$ Ry/bohr. The relaxation and self-consistent calculations were performed on a 6×6×1 k-point mesh of wavevectors, three mutual layer stackings: top, hollow and bridge one – were studied for a structure with CDW (see Figure S12d-f) with the aim to find the most energetically favorable configuration. Moreover, the case of monolayer 1T-$TaS_2$ with CDW was also simulated using the DFT approach.

To interpret the STM data and understand the atomically resolved features recorded on 1T-$TaS_2$, we employed the theoretical model of 1L 1T-$TaS_2$ shown in Figure S12a. This model is based on DFT-calculated displacements of sulfur and tantalum atoms that occur during the formation of David-star clusters in the commensurate CDW (CCDW) phase. The model represents the fully relaxed structure (Figure S12a), where both the David-star motif (marked in violet, commonly used to describe the PLD pattern based on Ta displacements) and the equiangular (EA) hexagon (marked in blue, introduced to describe the CDW structure via sulfur atoms)[17] are shown. Red, blue, cyan, and green arrows indicate the displacements of sulfur atoms labeled 1-4, while the black rhombus marks the unit cell of the CCDW superstructure.

The image in Figure S12b was constructed from the model in Figure S12a to visualize more clearly the vertical displacements of the sulfur atoms in the CCDW phase. The Z-component of the displacement from the model (Figure S12a) was used to generate a height-map representation in which the raster points correspond to the positions of the topmost sulfur atoms, and their intensities are proportional to the magnitude of the Z-displacement. The resulting image was then smoothed using Gaussian filtering and rendered using a false-color scale. This produces a map (Figure S12b) that reflects the topographic modulation of the sulfur layer in the model of Figure S12a. The labeled features in Figure S12b highlight key sulfur atom positions also identifiable in the experimental STM image of bulk 1T-$TaS_2$ (Figure S12c). Comparison of the theoretical model (Figure S12a,b) with the experimental STM data (Figure S12c) reveals excellent agreement.

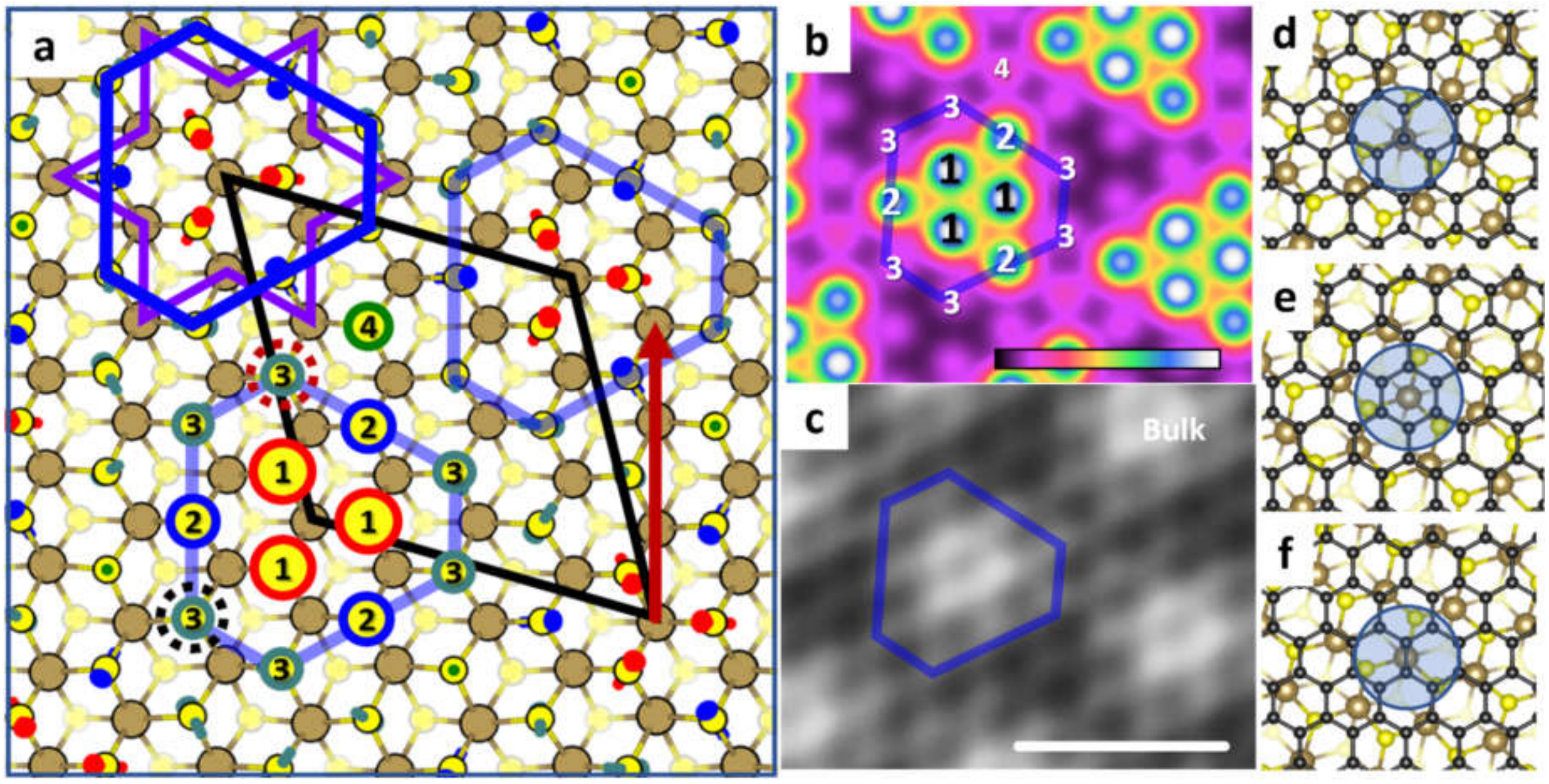

**Figure S12.** (a) Ball and stick model of $1T\text{-}TaS_2$ with supercell, Star-of-David, and EA hexagon indicated using black, purple, and blue colors. Sulfur atoms forming the EA hexagon are indicated using 1-4. Arrows show the displacement of sulfur atoms as a result of PLD formation. (b) Height map constructed from DFT-calculated sulfur atom displacements. Dark and bright colors correspond to lower and higher vertical positions of sulfur atoms, respectively. Scale bar – 1 nm. (c) FFT-enhanced atomic-resolution STM images recorded on bulk $1T\text{-}TaS_2$. Scale bars – 1 nm. (d) Top, (e) hollow, and (f) bridge positions of graphene (gray balls) with respect to 1L $1T\text{-}TaS_2$.

## $TaS_2$ and tantalum oxides

The second stage of modelling was focused on the structural and electronic properties of four monolayer structures presented in Figure 5d-g: 1×1 cells for 1T-$TaS_2$, 1T-TaSO, 1T-$TaO_2$ and 2×2 cell for δ-$Ta_2O_5$, based on the structure reported in ref 18. For each case, the lattice constant and then atomic positions were fully optimized (the latter using a BFGS algorithm), yielding the values of 0.3346 nm, 0.3152 nm, 0.2981 nm and 0.7113 nm, respectively, for relaxation on a 32×32 mesh of wavevectors for a 1×1 cell and 8×8 for 2×2 cell, with force threshold of $10^{-4}$ Ry/bohr. In order to simulate monolayer behavior, a slab geometry with a vacuum exceeding 18 Å in each case was used in our calculations. The band structure was calculated along the Γ-K-M-Γ path in the 1st Brillouin zone after a self-consistent calculation performed on a denser mesh of 64×64 wavevectors for a 1×1 cell or 16×16 for a 2×2 cell. The obtained band structures are shown in Figure 5d-g. The calculated 1T-$TaS_2$, 1T-$TaO_2$, and Janus 1T-TaSO structures exhibit metallic behavior, with the $TaS_2$ and TaSO band structures showing significant similarities in the vicinity of the Fermi level. Note that for $TaO_2$, a gap is developed below the band crossing the Fermi level. On the other hand, δ-$Ta_2O_5$ shows insulating behavior, with a direct band gap of 2.40 eV at the Γ point. The gap value was increased to 2.64 eV according to our DFT+U calculation with U=1.35 eV applied to Ta atoms, following ref 19.

## TaSO

To get deeper insight into the properties of monolayer Janus TaSO, we have carried out DFT calculations for three structures (with O atoms in hollow, top and bridge positions) to evaluate their energetic stability (see Figure S13a-d). It was found that the hollow structure exhibits the lowest total energy, being structurally most similar to $TaS_2$ (with a single layer of S atoms replaced with O atoms), whereas the total energy of top and bridge polymorphs is higher by more than 0.5 eV per supercell. To complete the physical picture, we calculated the electronic band structure for all the considered TaSO polymorphs (Figure S13b-d). The results show that the band structure of the most energetically stable hollow TaSO structure (Figure S13b) shows significant similarity to a $TaS_2$ monolayer (Figure S13a), whereas top and bridge polymorphs of TaSO differ qualitatively from the $TaS_2$ case. All the considered structures exhibit clear metallic behavior. It can be further observed that, in the TaSO case, the electronic bands show a distinct splitting caused by the spin-orbit interaction emerging due to symmetry breaking in Janus geometry.

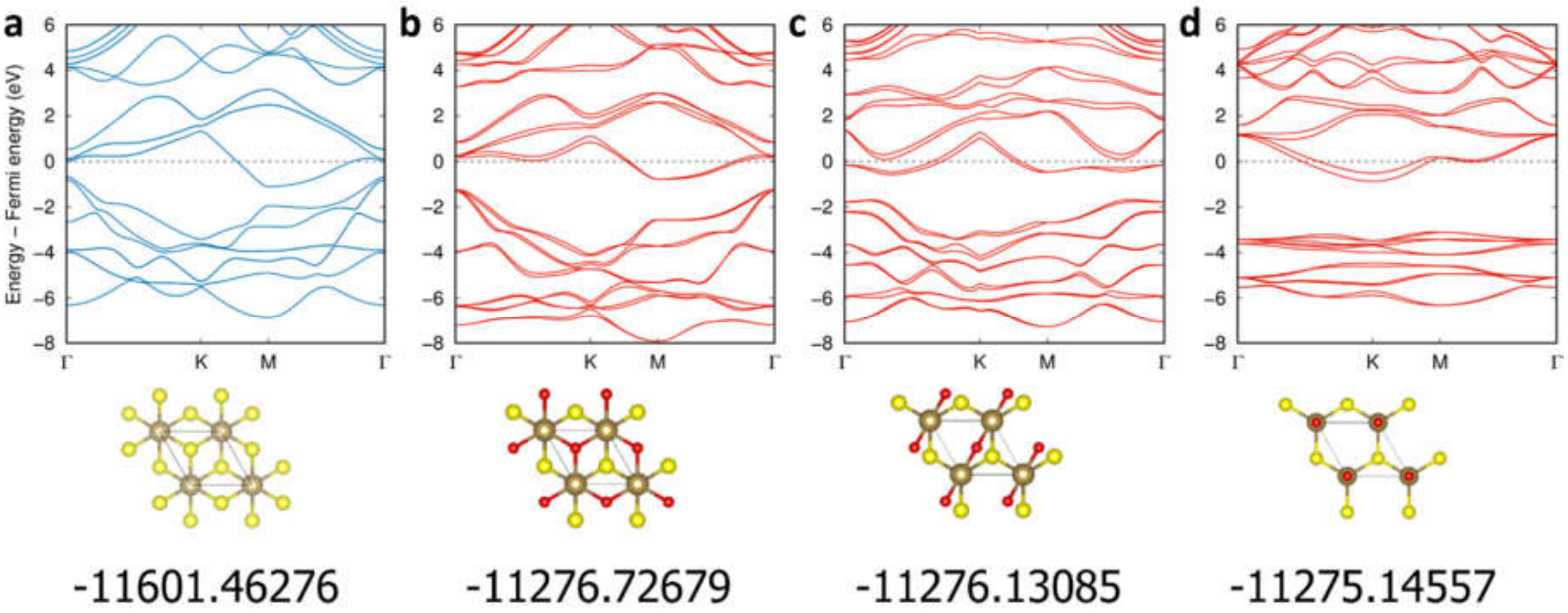

**Figure S13.** DFT-calculated electronic band structures of (a) pristine 1T-$TaS_2$ and TaSO in three different stacking configurations relative to the 1T-$TaS_2$ lattice: (b) hollow, (c) bridge, and (d) top. The atomic models shown below each panel illustrate the corresponding relaxed geometries. The total energies (in eV per unit cell) obtained from DFT calculations for pristine 1T-$TaS_2$ and for the three TaSO stacking configurations (hollow, bridge, and top) are indicated below the respective structural models. The total energies are directly compared only between the three TaSO configurations, which have identical chemical compositions.

## $Ta_2O_{5-x}S_x$

In addition, we have performed DFT modelling of monolayers of $Ta_2O_{5-x}S_x$ based on $\delta$-$Ta_2O_5$ structure, ranging from $x=0$ (Figure S14a, pure $Ta_2O_5$) to $x=3$ (Figure S14h, a structure with all O atoms located out of the Ta plane substituted with S). The calculated electronic band structures show the existence of a gap for $x<2.5$ (the largest gap corresponds to the pure $Ta_2O_5$ case). The S content of at least $x=2.5$ causes the gap to close, and the system acquires metallic character. The data support the view of energy gap opening both in $Ta_2O_5$ and in partially sulphurized structures.

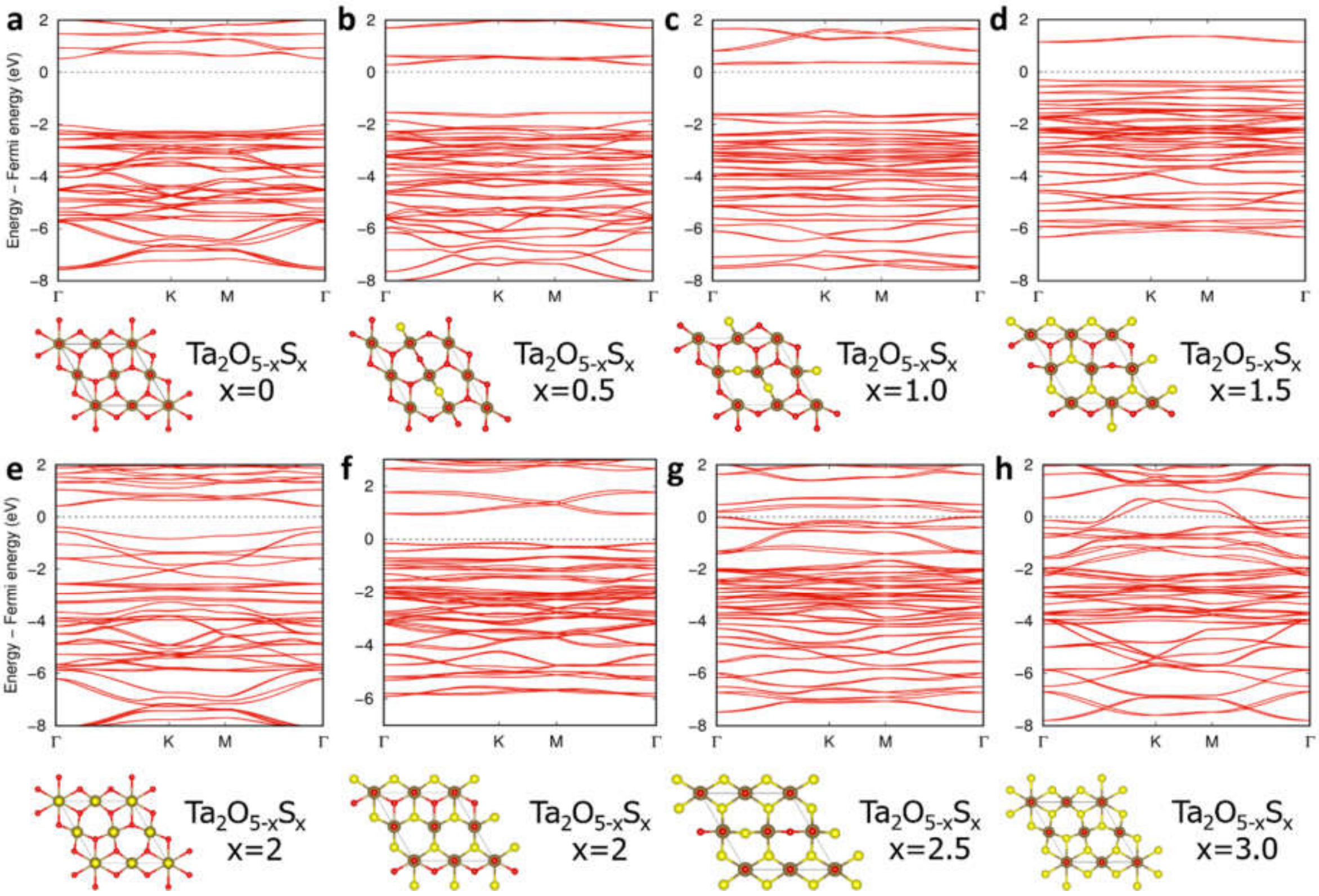

**Figure S14.** (a-h) DFT-calculated electronic band structures for eight different $Ta_2O_{5-x}S_x$ configurations.

## 7. LEED measurements.

In Figure S15, we showed the difference between the LEED pattern recorded for the sample under UHV conditions and exfoliation in the air. Note that the LEED pattern for the sample exfoliated and exposed to air for only a few minutes shows significantly reduced quality, with the diffraction spots associated with the CDW nearly disappearing. This indicates rapid surface degradation and a pronounced attenuation of the CDW-related diffraction features under short-term ambient exposure.

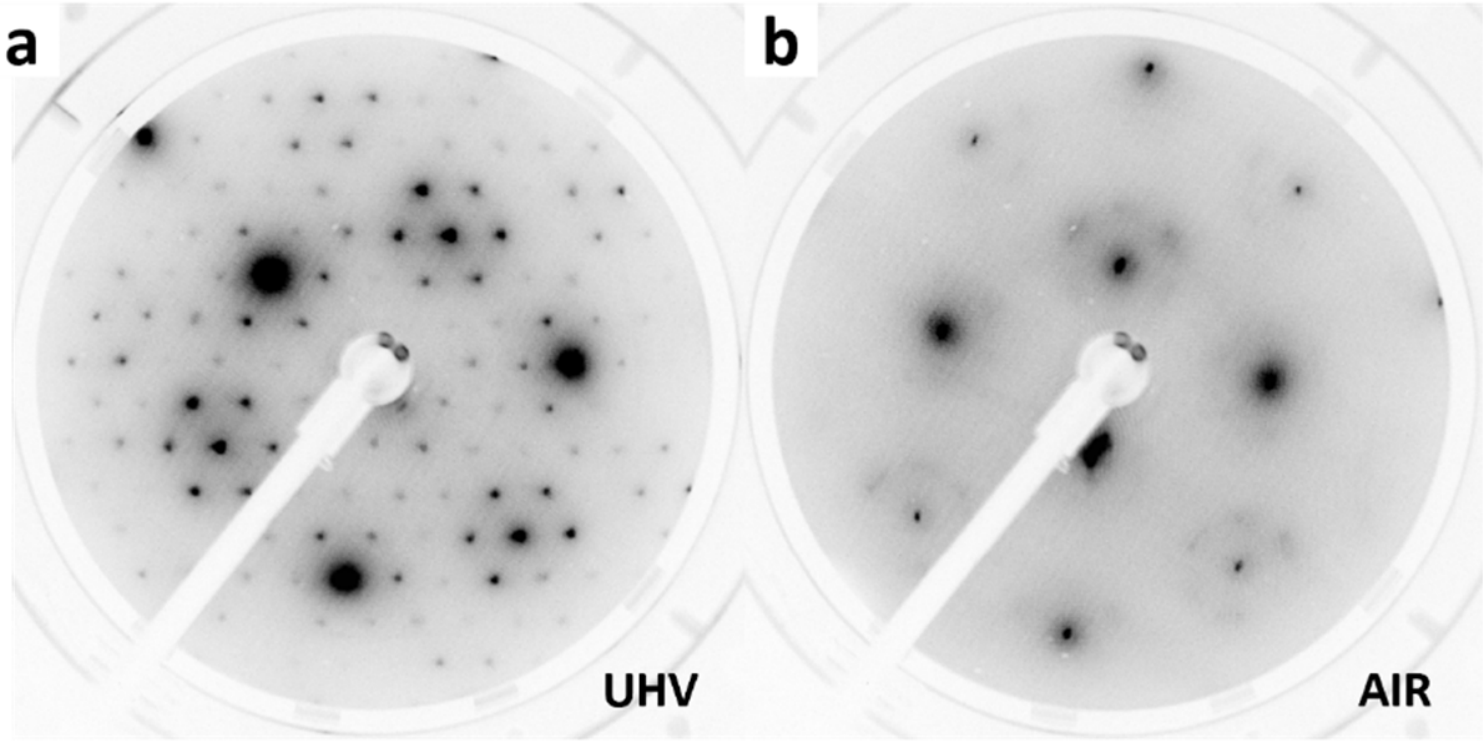

**Figure S15.** LEED patterns of $1T\text{-}TaS_2$: (a) immediately after exfoliation under UHV conditions, and (b) after a few minutes of exposure to air.

## 8. WF values of 1T-$TaS_2$ and $Ta_2O_5$.

According to our calculations, the WF of 1T-$TaS_2$ is approximately 5.1 eV, which is in good agreement with the literature value of about 5.2 eV.[20,21] Both our KPFM measurements and previously published results indicate that the SP of pristine, non-oxidized 1T-$TaS_2$ is lower than that of the oxidized regions, suggesting that the effective WF of the oxidized surface is lower than that of pristine 1T-$TaS_2$.

Literature reports show that the WF of amorphous $Ta_2O_5$ spans a broad range, typically from approximately 4.0 to 5.1 eV,[22–25] which is qualitatively consistent with our experimental observations. It is important to emphasize that our DFT calculations were performed for crystalline, stoichiometric $Ta_2O_5$, whose WF can differ substantially from that of the amorphous oxide commonly formed under ambient oxidation conditions. Therefore, our calculated WF values for $Ta_2O_5$ were not used for direct quantitative comparison with the experimental KPFM data.

Furthermore, the WF values obtained from KPFM measurements on oxidized 1T-$TaS_2$ surfaces should be interpreted as spatial averages over chemically heterogeneous regions composed of various tantalum suboxides, each characterized by different local WF values.

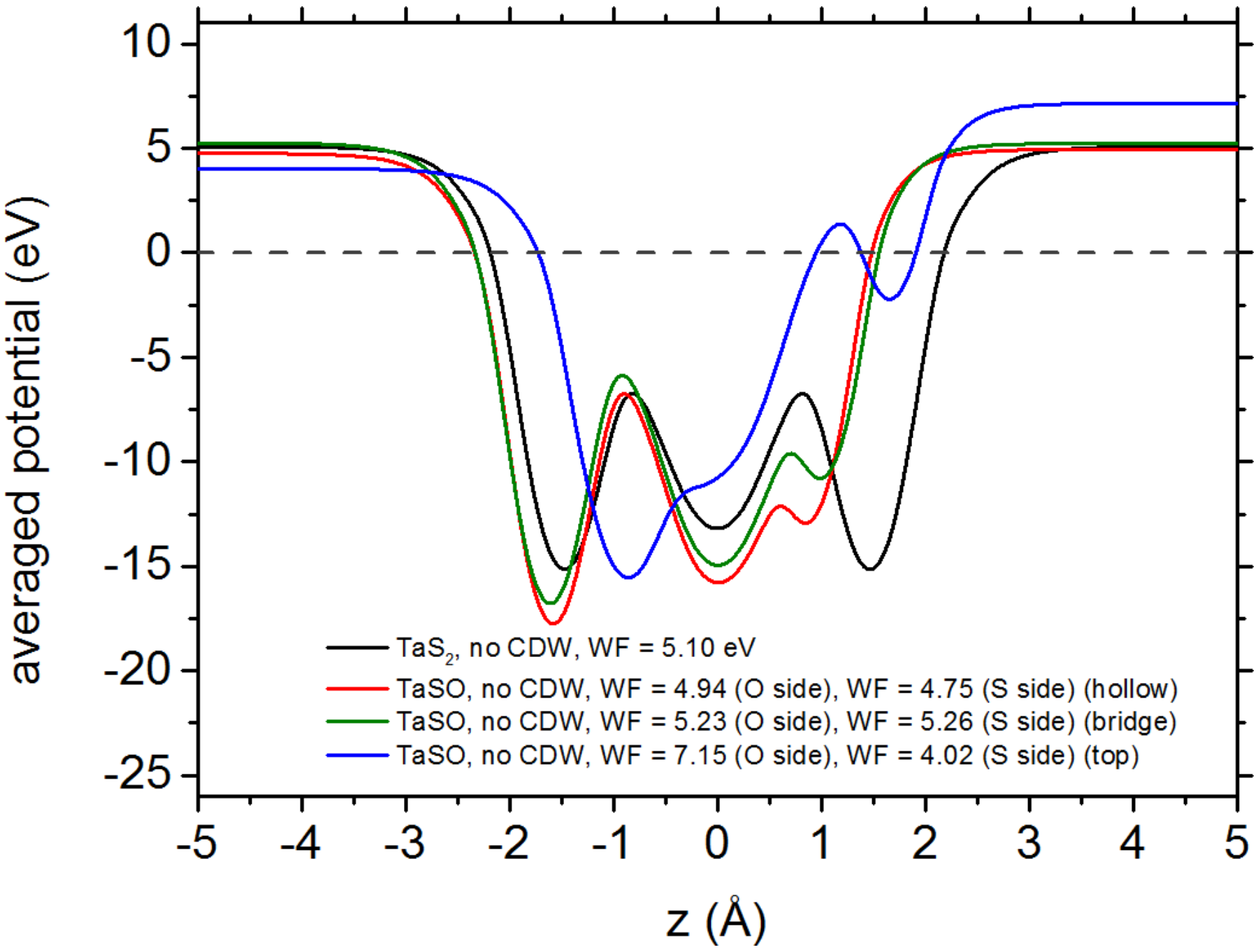

**Figure S16.** DFT-calculated averaged electrostatic potential profiles and work functions of 1T-$TaS_2$ and three structural configurations (hollow, bridge, and top) of Janus TaSO.

# REFERENCES

(1) Martincová, J.; Otyepka, M.; Lazar, P. Oxidation of Metallic Two-Dimensional Transition Metal Dichalcogenides: 1T-$MoS_2$ and 1T-$TaS_2$. *2D Mater.* **2020**, *7* (4), 045005.

(2) Szoszkiewicz, R. Local Interactions of Atmospheric Oxygen with $MoS_2$ Crystals. *Materials (Basel).* **2021**, *14* (20), 5979.

(3) Maguire, P.; Jadwiszczak, J.; O’Brien, M.; Keane, D.; Duesberg, G. S.; McEvoy, N.; Zhang, H. Defect-Moderated Oxidative Etching of $MoS_2$. *J. Appl. Phys.* **2019**, *126* (16).

(4) Silberberg, M. S. *Principles of General Chemistry 2nd Ed.*, Second.; Hodge, T., Nemmers, D., Eds.; Timp Thomas: New York, 2010.

(5) Eriksen, K. M.; Jensen, C. K.; Rasmussen, S. B.; Oehlers, C.; Bal’zhinimaev, B. S.; Fehrmann, R. EPR Spectroscopic Characterization of $DeNO_x$ and $SO_2$ Oxidation Catalysts and Model Systems. *Catal. Today* **1999**, *54* (4), 465–472.

(6) Agin, F.; Fauteux-Lefebvre, C.; Thibault, J. Optimal Design of Catalytic Conversion of $SO_2$ to $SO_3$ via Machine Learning. *J. Mach. Intell. Data Sci.* **2025**, *6*.

(7) Ram, M.; Roy, A.; Haldar, K. K. Exploring the Synergistic Electrochemical Benefits of a Niobium-Doped $MoO_3/Ta_2O_5$ Catalyst for an Enhanced Oxygen Evolution Reaction. *Eur. J. Inorg. Chem.* **2025**, *28* (17).

(8) Ruiyi, L.; Tao, W.; Xiulan, S.; Yirui, S.; Zaijun, L.; Yongqiang, Y. Synthesis of $Ta_2O_5$ by Introducing Graphene Quantum Dot with Excellent Photocatalytic Performance for Degradation of Tetracycline. *J. Alloys Compd.* **2023**, *968*, 171757.

(9) Krishnaprasanth, A.; Seetha, M. Solvent Free Synthesis of $Ta_2O_5$ Nanoparticles and Their Photocatalytic Properties. *AIP Adv.* **2018**, *8* (5).

(10) Ahn, G.; Ryu, S. Reversible Sulfuric Acid Doping of Graphene Probed by In-Situ Multi-

Wavelength Raman Spectroscopy. *Carbon N. Y.* **2018**, *138*, 257–263.

(11) Carr, A. J.; Lee, S. E.; Uysal, A. Ion and Water Adsorption to Graphene and Graphene Oxide Surfaces. *Nanoscale* **2023**, *15* (35), 14319–14337.

(12) Peng, Z.; Yang, R.; Kim, M. A.; Li, L.; Liu, H. Influence of $O_2$, $H_2O$ and Airborne Hydrocarbons on the Properties of Selected 2D Materials. *RSC Adv.* **2017**, *7* (43), 27048–27057.

(13) Bhatt, M. D.; Kim, H.; Kim, G. Various Defects in Graphene: A Review. *RSC Adv.* **2022**, *12* (33), 21520–21547.

(14) Bissett, M. A.; Konabe, S.; Okada, S.; Tsuji, M.; Ago, H. Enhanced Chemical Reactivity of Graphene Induced by Mechanical Strain. *ACS Nano* **2013**, *7* (11), 10335–10343.

(15) Lee, H. J.; Hwang, J.; Hong, H. C.; Hwang, Y. W.; Lee, J.; Cho, G.; Choi, D.; Cho, K.; Lee, H. C. Electrochemical Reactivity of Graphene under Mechanical Strain. *J. Mater. Chem. A* **2025**, *13* (29), 23696–23705.

(16) Kropp, T.; Mavrikakis, M. Effect of Strain on the Reactivity of Graphene Films. *J. Catal.* **2020**, *390*, 67–71.

(17) Lutsyk, I.; Szalowski, K.; Krukowski, P.; Dabrowski, P.; Rogala, M.; Kozlowski, W.; Le Ster, M.; Piskorski, M.; Kowalczyk, D. A.; Rys, W.; Dunal, R.; Nadolska, A.; Toczek, K.; Przybysz, P.; Lacinska, E.; Binder, J.; Wysmolek, A.; Olszowska, N.; Kolodziej, J. J.; Gmitra, M.; Hattori, T.; Kuwahara, Y.; Bian, G.; Chiang, T.-C.; Kowalczyk, P. J. Influence of Structural Defects on Charge Density Waves in 1T-$TaS_2$. *Nano Res.* **2023**, *16* (8), 11528–11539.

(18) Fukumoto, A.; Miwa, K. Prediction of hexagonal $Ta_2O_5$ structure by first-principles calculations. *Phys. Rev. B* **1997**, *55* (17), 11155–11160.

(19) Ivanov, M. V.; Perevalov, T. V.; Aliev, V. S.; Gritsenko, V. A.; Kaichev, V. V. Electronic Structure of $\delta$-$Ta_2O_5$ with Oxygen Vacancy: Ab Initio Calculations and Comparison with Experiment. *J. Appl. Phys.* **2011**, *110* (2).

(20) Altvater, M. A.; Tilak, N.; Rao, S.; Li, G.; Won, C.-J.; Cheong, S.-W.; Andrei, E. Y. Charge Density Wave Vortex Lattice Observed in Graphene-Passivated 1T-$TaS_2$ by Ambient Scanning Tunneling Microscopy. *Nano Lett.* **2021**, *21* (14), 6132–6138.

(21) Shimada, T.; Ohuchi, F. S.; Parkinson, B. A. Work Function and Photothreshold of Layered Metal Dichalcogenides. *Jpn. J. Appl. Phys.* **1994**, *33* (5R), 2696.

(22) Chun, W.-J.; Ishikawa, A.; Fujisawa, H.; Takata, T.; Kondo, J. N.; Hara, M.; Kawai, M.; Matsumoto, Y.; Domen, K. Conduction and Valence Band Positions of $Ta_2O_5$, TaON, and $Ta_3N_5$ by UPS and Electrochemical Methods. *J. Phys. Chem. B* **2003**, *107* (8), 1798–1803.

(23) Narangari, P. R.; Karuturi, S. K.; Wu, Y.; Wong-Leung, J.; Vora, K.; Lysevych, M.; Wan, Y.; Tan, H. H.; Jagadish, C.; Mokkapati, S. Ultrathin $Ta_2O_5$ Electron-Selective Contacts for High Efficiency InP Solar Cells. *Nanoscale* **2019**, *11* (15), 7497–7505.

(24) Ezhilvalavan, S.; Tseng, T.-Y. Electrical Properties of $Ta_2O_5$ Thin Films Deposited on Cu. *Thin Solid Films* **2000**, *360* (1–2), 268–273.

(25) Zhuo, V. Y.-Q.; Jiang, Y.; Li, M. H.; Chua, E. K.; Zhang, Z.; Pan, J. S.; Zhao, R.; Shi, L. P.; Chong, T. C.; Robertson, J. Band Alignment between $Ta_2O_5$ and Metals for Resistive Random Access Memory Electrodes Engineering. *Appl. Phys. Lett.* **2013**, *102* (6).